\documentclass[
preprint,
amsmath,
amssymb,
aps,
prd
]{revtex4-2}
\usepackage{mathrsfs}
\usepackage{booktabs}
\usepackage{graphicx}
\usepackage{dcolumn}
\usepackage{bm}
\usepackage{hyperref}
\usepackage{xcolor} 
\usepackage{color} 
\makeatletter

\renewcommand{\@seccntformat}[1]{\csname the#1\endcsname\quad}
\renewcommand{\section}{%
  \@startsection{section}{1}{\z@}%
  {0.8cm plus 1ex minus .2ex}%
  {1cm}%
  {\normalfont\large\bfseries\raggedright}%
}
\makeatother
\makeatletter
\def\@hangfrom@section#1#2#3{%
  \@hangfrom{#1#2}#3%
}
\makeatletter
\renewcommand{\p@subsection}{}
\renewcommand{\p@subsubsection}{}
\makeatother

\begin{document}
\title{Low-scale leptogenesis implications of \\
the residual CP symmetry scenario}
\author{Shuai Zhang}
\author{Zhen-hua Zhao}
\email[Corresponding author: ]{zhaozhenhua@lnnu.edu.cn}
\affiliation{School of Physics and Electronic Technology, Liaoning Normal University, Dalian 116029, China}
\affiliation{Center for Theoretical and Experimental High Energy Physics, Liaoning Normal University, Dalian 116029, China}
\date{\today}

\begin{abstract}
In this paper, we investigate the leptogenesis implications of a specific scenario within the type-I seesaw framework involving three right-handed neutrinos~(RHNs): all three RHNs participate in the generation of light-neutrino masses, whereas only two of them are responsible for leptogenesis; moreover, the CP violation necessary for leptogenesis arises exclusively from either the Dirac phase or the relevant Majorana-phase combination of the PMNS neutrino mixing matrix.
Such a scenario can be naturally realized via residual CP symmetries.
To render the leptogenesis mechanism potentially accessible to low-energy experiments, we focus on realizations of low-scale leptogenesis, which can be achieved through quasi-degenerate RHNs in either the resonant or the Akhmedov-Rubakov-Smirnov leptogenesis regimes.
For completeness, we consider two distinct RHN mass spectra: one with three quasi-degenerate states, and another with a  leptogenesis-sourcing pair accompanied by a much heavier state.
For each of these possibilities, we identify the parameter regions that allow for successful leptogenesis and explore their implications for low-energy observables, including the neutrinoless double-beta decay effective mass $m_{\beta\beta}$ and the active-sterile neutrino mixing strength and flavor compositons.
\end{abstract}
\maketitle

\clearpage
\section{Introduction}
One of the most profound puzzles in modern cosmology and particle physics is the baryon asymmetry of the Universe~(BAU): the Universe contains a significant excess of baryons over antibaryons, as quantified by the baryon-to-entropy ratio,
\begin{equation}
Y_B\equiv\frac{n_B-n_{\bar B}}{s}\simeq(8.69\pm0.04)\times10^{-11},
\label{eq:observed_YB}
\end{equation}
where $n_B$ and $n_{\bar B}$ are the baryon and antibaryon number densities, respectively, and $s$ denotes the entropy density.
The Standard Model~(SM) of particle physics alone fails to generate a sufficient amount of baryon asymmetry to account for this observed value. In this connection, the leptogenesis mechanism offers an elegant way out: it first produces a lepton asymmetry in the early Universe, a fraction of which is subsequently converted into the required baryon asymmetry via electroweak sphaleron processes~\cite{Sphaleron2014}.
A simple and compelling realization of this mechanism is afforded within the
type-I seesaw framework~\cite{Minkowski1977,MohapatraSenjanovic1980,Yanagida:1980xy, 
gellmann2013complexspinorsunifiedtheories,Glashow:1979nm}, which extends the SM with right-handed neutrinos~(RHNs) and naturally accounts for the tiny neutrino masses. 
The Majorana masses of the RHNs explicitly violate the lepton number, their Yukawa interactions supply the necessary CP violation, and the expansion of the Universe drives the system out of thermal equilibrium—thereby jointly furnishing all the essential ingredients for the generation of a lepton asymmetry~\cite{Fukugita:1986hr,Buchmuller:2005eh,Buchmuller:2004nz,Davidson:2008bu}.

However, the conventional type-I seesaw leptogenesis paradigm suffers from two major drawbacks.
On the one hand, for RHNs with a hierarchical mass spectrum, viable leptogenesis typically demands the mass of the lightest RHN to satisfy $M_1 \gtrsim 10^9\,\mathrm{GeV}$~\cite{Davidson:2002qv}.
This high mass scale renders RHNs inaccessible to direct experimental detection. 
It is therefore crucial to explore alternative mechanisms capable of generating the observed baryon asymmetry at significantly lower scales. 
One of the most compelling low-scale leptogenesis scenarios relies on quasi degeneracy of relevant RHNs, where successful leptogenesis can be achieved at the TeV or even GeV scale. 
In this regime, the relevant CP asymmetries are resonantly enhanced, allowing the observed baryon asymmetry to be reproduced with RHN masses far below those required in standard leptogenesis with hierarchical RHNs~\cite{ PilaftsisUnderwood2004,ARS1998}.
Such low-mass RHNs lie within the reach of current and upcoming experimental facilities, thereby offering promising prospects for direct experimental detection.

On the other hand, the full type-I seesaw model with three RHNs contains far more parameters than can be probed by low-energy neutrino experiments (see Section~\ref{sec:2}): beyond three RHN masses, six free parameters reside in the matrix $R$ of the Casas-Ibarra~(CI) parametrization~\cite{CasasIbarra2001} for the neutrino Yukawa couplings (see Eq.~\eqref{eq:Yukawa_loop} below).
Consequently, leptogenesis can in principle be entirely decoupled from low-energy CP violation.
In this connection, a theoretically and phenomenologically appealing possibility is that the CP violation required for leptogenesis originates entirely from the low-energy phases of the Pontecorvo-Maki-Nakagawa-Sakata~(PMNS) matrix~\cite{Pascoli:2006ie,Pascoli:2006ci,Branco:2006ce,Uhlig:2006xf,Anisimov:2007mw,Moffat:2018smo}.
Theoretically, this scenario can be naturally realized in specific classes of seesaw models where the entries of $R$ are either real or purely imaginary.
In this scenario, the generation of the baryon asymmetry can be directly linked to CP-violating effects accessible to
low-energy neutrino experiments, including neutrino oscillations and neutrinoless double-beta decays.

A combination of the scenarios outlined above, namely low-scale leptogenesis with the PMNS phases serving as the sole source of CP violation, endows the model with the merits of both frameworks, yielding stronger predictive power and enhanced testability.
Such a setup has already attracted considerable attention in the literature, where the possibility that the PMNS phases constitute the unique source of CP violation has been examined for quasi-degenerate spectrum involving two RHNs~\cite{Hernandez:2016kel,Granelli:2023tcj,Asaka:2018hyk,Zhao:2024uid} as well as three RHNs~\cite{Abada:2018oly,Moffat:2018smo,Xing:2020ghj, Zhao:2021efc,Granelli:2026qss}.

These considerations motivate us to investigate an intermediate benchmark scenario between the minimal two RHN framework and the fully general three RHN seesaw model.
In this setup, all three RHNs contribute to the generation of light-neutrino masses, but only a pair of them is responsible for leptogenesis.
The resulting parameter space is broader than that of the two RHN case yet more constrained compared with the generic three RHN framework.
More importantly, this construction retains the rich phenomenology associated with three RHNs while keeping the leptogenesis dynamics tractable.
It is interesting to note that such a scenario can be naturally realized within flavor models built upon residual CP symmetries~\cite{ChenDingKing2016,Hagedorn_2017} or sequential dominance~\cite{King_2007}.
Thus, the scenarios considered here constitute experimentally testable benchmarks that are appealing from both theoretical and phenomenological perspectives.
For completeness, we will consider two distinct mass patterns for three RHNs.
The first features a quasi-degenerate RHN pair alongside a significantly heavier third RHN state, hereafter referred to as the two quasi-degenerate~(2QD) scenario.
The second features a fully quasi-degenerate spectrum of all three RHNs, defined as the 3QD scenario.

The remainder of this paper is organized as follows. Section~\ref{sec:2} introduces the theoretical framework for the scenarios studied in this paper. 
Section~\ref{sec:3} specifies the sole CP-violating source considered and establishes our benchmark leptogenesis setup with both 2QD and 3QD mass patterns. 
Section~\ref{sec:4} presents the leptogenesis consequences of these scenarios. 
Section~\ref{sec:5} discusses their other phenomenological implications. 
Finally, Section~\ref{sec:6} summarizes the main conclusions.

\section{\label{sec:2}The framework}

This section sets out the theoretical framework for our benchmark type-I seesaw scenario with three RHNs, where all of them participate in generating light-neutrino masses while only a pair of them contributes to leptogenesis.

We consider an extension of the SM that includes three RHNs $N_{I} \;(I=1,2,3)$, described by the following Lagrangian
\begin{equation}
\mathcal L=\mathcal L_{\rm SM}+i\,\overline{N_{I}}\gamma^\mu\partial_\mu N_{I}
-\left(
Y_{\alpha I}\,\overline{L_\alpha}\widetilde{H}\,N_{I}
+\frac{1}{2}[M_R]_{IJ}\,
\overline{N_{I}^{\,c}}\,N_{J}
+\mathrm{h.c.}
\right),
\end{equation}
where $\mathcal L_{\rm SM}$ denotes the SM Lagrangian, while $L_\alpha\;(\alpha=e,\mu,\tau)$ and $H$ are lepton and Higgs doublets, respectively.
$Y_{\alpha I}$ are the neutrino Yukawa couplings, and $M_R$ is Majorana mass matrix of RHNs.
Without loss of generality, we work in the basis where the charged-lepton mass matrix and the RHN Majorana mass matrix are diagonal.

Within the type-I seesaw framework, tiny active neutrino masses naturally emerge under the hierarchical mass condition
\begin{equation}
M_I \gg |(M_D)_{\alpha I}|=|Y_{\alpha I} v|,
\end{equation}
where $M_I$ denotes the mass of the $I$-th RHN and $v$ is the Higgs vacuum expectation value. 
Subject to this hierarchy, the three light neutrinos obtain the effective Majorana mass matrix
\begin{equation}
M_\nu=-M_D M_R^{-1}M_D^{T}.
\end{equation}
This mass matrix is diagonalized as
\begin{equation}
U^\dagger M_\nu U^*
=D_\nu
=\mathrm{diag}(m_1,m_2,m_3),
\end{equation}
where $m_i$ denote the light-neutrino masses, and $U$ is the PMNS neutrino mixing matrix parametrized as
\begin{equation}
U =\begin{pmatrix}
    c_{12}c_{13} & s_{12}c_{13} & s_{13} e^{-i\delta} \\
    -s_{12}c_{23} - c_{12}s_{23}s_{13}e^{i\delta} & c_{12}c_{23} - s_{12}s_{23}s_{13}e^{i\delta} & s_{23}c_{13} \\
    s_{12}s_{23} - c_{12}s_{23}s_{13}e^{i\delta} & -c_{12}s_{23} - s_{12}c_{23}s_{13}e^{i\delta} & c_{23}c_{13}
\end{pmatrix}
\begin{pmatrix}
    1 &  &  \\
     & e^{i\alpha_{21}/2} &  \\
     &  & e^{i\alpha_{31}/2}
\end{pmatrix}.
\end{equation}
Here $c_{ij}=\cos \theta_{ij}$ and $s_{ij}=\sin \theta_{ij}$. 
The parameter $\delta$ is the Dirac phase, while $\alpha_{21}$ and $\alpha_{31}$ are the two Majorana phases.
Global fits to three-flavor neutrino oscillation data~\cite{Esteban:2024eli} tightly constrain the neutrino
mixing angles $\theta_{ij}$ and the mass-squared differences $\Delta m_{ij}^{2}\equiv m_i^{2}-m_j^{2}$, whose best-fit values are summarized in Table~\ref{table:difference}.
In line with recent JUNO experimental results for the neutrino mass ordering~\cite{junocollaboration2026}, we exclusively adopt the normal ordering~(NO) with $m_1<m_2<m_3$ throughout this work.

\begin{table}[htbp]
\centering
\begin{tabular}{c|c|c|c|c|c}
\hline
& $\theta_{12}$
& $\theta_{13}$
& $\theta_{23}$
& $\Delta m_{21}^{2}\,(\mathrm{eV}^{2})$
& $\Delta m_{31}^{2}\,(\mathrm{eV}^{2})$ \\
\hline
$\mathrm{NO}$
& $33.68^\circ$
& $8.56^\circ$
& $43.3^\circ$
& $7.49\times10^{-5}$
& $2.513\times10^{-3}$ \\
\hline
\end{tabular}
\caption{Neutrino oscillation parameters for the NO, taken from the NuFit~6.0 global fit analysis~\cite{Esteban:2024eli}.}
\label{table:difference}
\end{table}

The neutrino Yukawa coupling matrix $Y$ is of fundamental importance in the type-I seesaw framework, as it governs low-energy neutrino observables, the baryon asymmetry produced via leptogenesis, and the weak-interaction phenomenology of heavy RHNs.
The CI parametrization offers an elegant and systematic reconstruction of it using experimentally measured low-energy neutrino inputs and additional free parameters, which takes the form
\begin{equation}
Y=
\frac{i}{v}\,
U_{\rm PMNS}\sqrt{D_m}\,R\sqrt{D_M},
\label{eq:Yukawa_loop}
\end{equation}
with $\sqrt{D_m} = (\sqrt{m_1}, \sqrt{m_2}, \sqrt{m_3})$ and $\sqrt{D_M} = (\sqrt{M_1}, \sqrt{M_2}, \sqrt{M_3})$.
Here $R$ denotes a complex orthogonal rotation matrix, which can be generally decomposed as $R = R_{23}R_{13}R_{12}$ in terms of three elementary rotations
\begin{equation}
\begin{aligned}
R_{23}(\omega_1)&=
\begin{pmatrix}
1 & 0 & 0 \\
0 & \cos\omega_1 & \sin\omega_1 \\
0 & -\sin\omega_1 & \cos\omega_1
\end{pmatrix},
\quad
R_{13}(\omega_2)=
\begin{pmatrix}
\cos\omega_2 & 0 & \sin\omega_2 \\
0 & 1 & 0 \\
-\sin\omega_2 & 0 & \cos\omega_2
\end{pmatrix},
\\[1em]
R_{12}(\omega_3)&=
\begin{pmatrix}
\cos\omega_3 & \sin\omega_3 & 0 \\
-\sin\omega_3 & \cos\omega_3 & 0 \\
0 & 0 & 1

\end{pmatrix},
\end{aligned}
\label{eq:Rij}
\end{equation}
where the rotation angles $\omega_i$ are generally complex-valued parameters.
A prominent virtue of the CI parametrization is that the reconstructed Yukawa matrix automatically satisfies all low-energy neutrino experimental constraints, while cleanly separating measurable neutrino parameters from the undetermined high-energy degrees of freedom brought by heavy RHNs.
All residual Yukawa freedoms unconstrained by low-energy neutrino data are fully encoded in the rotation matrix $R$.
As discussed in the Introduction, leptogenesis can originate solely from the low-energy CP-violating phases of $U_{\mathrm{PMNS}}$ if the entries of $R$ are either real or purely imaginary. Motivated by the phenomenological simplicity and natural theoretical realization of this scenario, we focus on this class of $R$ matrices and further adopt a minimal benchmark: only one of the three rotation angles $\omega_1$, $\omega_2$, and $\omega_3$ is nonvanishing, while the other two are zero. This simplified configuration guarantees that leptogenesis is driven solely by the low-energy PMNS CP phases, with only a pair of RHNs contributing to the generation of the baryon asymmetry (see discussions around Eq.~\eqref{epsilo}).

However, for a single purely imaginary CI rotation angle, $\omega=i\eta$ with $\eta\in\mathbb R$, the off-diagonal entry of $H\equiv Y^\dagger Y$ (which controls the CP asymmetry of RHN decays) is purely imaginary, implying that $H_{JI}=-H_{IJ}$. 
While the resonant CP asymmetry depends on the combination $M_I H_{JI}+M_J H_{IJ}$ (see Eq.~\eqref{epsilo}),  
this combination reduces to $M_I H_{JI}+M_J H_{IJ}=(M_J-M_I)H_{IJ}$, introducing an additional suppression proportional to the small mass splitting between the two nearly degenerate RHNs. 
This cancellation suppresses the resonant CP asymmetry in the restricted single-imaginary-angle setup, as discussed in Ref.~\cite{Zhao:2024RGE}. 
For this reason, the present analysis focuses on scenarios with a real CI rotation angle, such that the entries of $R$ are real.

\section{\label{sec:3}CP-violating source and leptogenesis setups}
\begin{figure*}[htbp]
\centering
\includegraphics[width=1\textwidth]{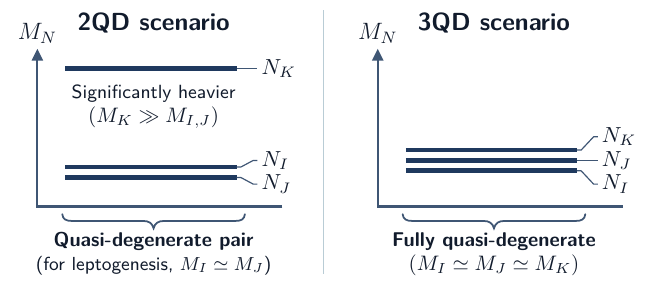}
\caption{Schematic illustration of the RHN mass spectra
in the 2QD (left) and 3QD (right) scenarios.
Here $N_I N_J$ denotes the leptogenesis-sourcing RHN pair,
and $N_K$ denotes the remaining RHN.}
\label{fig:fig1}
\end{figure*}
As discussed in introduction, we consider the 2QD and 3QD scenarios for low-scale leptogenesis.
The corresponding RHN mass spectra are schematically shown in Fig.~\ref{fig:fig1}.
In this section, we describe the leptogenesis setup for each scenario and identify the relevant sources of CP violation in the PMNS matrix.
We take the leptogenesis-sourcing RHN pair $N_1N_2$ as an illustrative example.

\subsection{2QD scenario}
\label{sec:3.1}
\begin{table}[htbp]
\centering
\begin{tabular}{c|c|c|c}
\hline
CI rotation matrix
&
 leptogenesis-sourcing pair
&
Dirac phase scenario
&
Majorana phase scenario
\\
\hline
$R_{12}(\omega_3)$
&
$(N_1,N_2)$
&
$\delta$
&
$\alpha_{21}$
\\
\hline
$R_{13}(\omega_2)$
&
$(N_1,N_3)$
&
$\delta$
&
$\alpha_{31}$
\\
\hline
$R_{23}(\omega_1)$
&
$(N_2,N_3)$
&
$\delta$
&
$\alpha_{31}-\alpha_{21}$
\\
\hline
\end{tabular}
\caption{Correspondence between the real CI rotation matrices, leptogenesis-sourcing RHN pairs responsible for leptogenesis, and the low-energy CP violation phases.}
\label{tab:CP_source}
\end{table}

\begin{figure*}[htbp]
\centering
\includegraphics[width=1\textwidth]{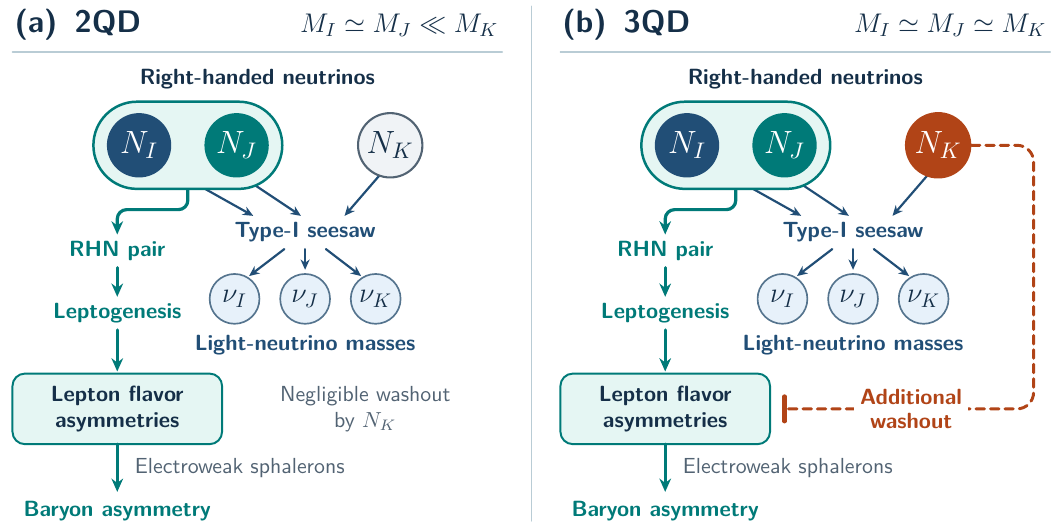}
\caption{Figures of light-neutrino mass generation and leptogenesis in the 2QD (left) and 3QD (right) scenarios.
In both scenarios, all three RHNs contribute to the generation of light-neutrino masses, while only the $N_I N_J$ pair generates the flavored CP asymmetries.
The dashed line indicates the additional washout induced by $N_K$ in the 3QD scenario.}
\label{fig:fig2}
\end{figure*}

In the 2QD scenario, two RHNs $N_I$ and $N_J$ form a quasi-degenerate pair with a common mass scale, while the remaining RHN $N_K$ is significantly heavier. 
The mass spectrum can be expressed as
\begin{equation}
M_I \simeq M_J\ll M_K.
\label{eq:two_resonant_spectrum}
\end{equation}
For the case in which the only nonvanishing rotation angle in the $R$ matrix corresponds to the indices $I$ and $J$ of the quasi-degenerate RHN pair. 
In this setup, leptogenesis is driven solely by the  RHN pair $N_IN_J$ and the relevant CP asymmetry can get resonantly enhanced. 
As illustrated in Fig.~\ref{fig:fig2}(a), the remaining RHN, $N_K$, still contributes to light-neutrino mass generation but is decoupled from the leptogenesis dynamics and does not participate in the associated washout processes (due to its heaviness relative to $N_I$ and $N_J$).
For each leptogenesis-sourcing RHN pair, two CP-violating sources are considered separately: the Dirac and Majorana phases in the $U_{\mathrm{PMNS}}$ matrix.
In the Dirac-only scenario, CP violation arises exclusively from the Dirac phase $\delta$, with both Majorana phases fixed at zero, whereas in the Majorana-only scenario (with $\delta=0$), only one or a combination of two Majorana phases takes effect at a time.
For the  cases of $R=R_{12}(\omega_3)$, $R_{13}(\omega_2)$ and $R_{23}(\omega_1)$, the relevant Majorana phases or their combination are $\alpha_{21}$, $\alpha_{31}$ and $\alpha_{31}-\alpha_{21}$, respectively. 
Specifically, the phase assignments corresponding to the three leptogenesis-sourcing RHN pairs are summarized in Table~\ref{tab:CP_source}.

Taking the $N_1N_2$ leptogenesis-sourcing pair as an example, we illustrate the construction of the benchmark setup.
For this configuration, the $R$ matrix contains only a single rotation $R_{12}(\omega_3)$, while the other rotation angles are zero.
In terms of the CI parametrization, the corresponding Yukawa couplings are explicitly given by
\begin{equation}
\begin{aligned}
Y_{\alpha1}
&=
\frac{i\sqrt{M_1}}{v}
\left(
\sqrt{m_1}\,U_{\alpha1}\cos\omega_3
+\sqrt{m_2}\,U_{\alpha2}\sin\omega_3
\right),\\
Y_{\alpha2}
&=
\frac{i\sqrt{M_2}}{v}
\left(
-\sqrt{m_1}\,U_{\alpha1}\sin\omega_3
+\sqrt{m_2}\,U_{\alpha2}\cos\omega_3
\right),\\
Y_{\alpha3}
&=
\frac{i\sqrt{M_3m_3}}{v}U_{\alpha3}.
\end{aligned}
\label{Yukawa}
\end{equation}
Here $U_{\alpha i}$ are the relevant entries of the PMNS matrix. From the definition $H\equiv Y^\dagger Y$, it follows that
\begin{equation}
\begin{aligned}
H_{11}
&=
\frac{M_1}{v^2}
\left(m_1{\cos^2\omega_3}+m_2{\sin^2\omega_3}\right),\\
H_{22}
&=
\frac{M_2}{v^2}
\left(m_1{\sin^2\omega_3}+m_2{\cos^2\omega_3}\right),\\
H_{33}
&=
\frac{M_3m_3}{v^2},\\
H_{12}&=H_{21}
=
\frac{\sqrt{M_1M_2}}{v^2}
(m_2-m_1)\sin\omega_3\cos\omega_3,\\
H_{13}&=H_{31}=H_{23}=H_{32}=0.
\end{aligned}
\label{H}
\end{equation}
In terms of $H$, the flavor-dependent CP asymmetry for the decay of $N_I$ in the resonant leptogenesis regime can be expressed as
\begin{equation}
\epsilon_{\alpha I}
\simeq
\sum_{J\neq I}
\frac{
\operatorname{Im}\!\left[
Y_{\alpha I}^{*}Y_{\alpha J}
\left(M_IH_{JI}+M_JH_{IJ}\right)
\right]
}{
8\pi H_{II}
}
\frac{
M_I\Delta M_{IJ}^{2}
}{
\left(\Delta M_{IJ}^{2}\right)^2
+M_I^2\Gamma_J^2
},
\label{epsilo}
\end{equation}
where $\Delta M_{IJ}^{2}\equiv M_I^2-M_J^2$ and $\Gamma_J$ denotes the decay width of $N_J$. 
For the case of $R = R_{12}(\omega_3)$, since $H_{13}=H_{23}=0$, all interference terms $\operatorname{Im}\!\left(Y_{\alpha I}^{*}Y_{\alpha J}H_{IJ}\right)$ involving $N_3$ are vanishing. 
Therefore, only the interference between $N_1$ and $N_2$ contributes to the CP asymmetry.
For this reason, $N_3$ is omitted from the leptogenesis dynamics, without contributing additional washout effect (due to its heaviness relative to $N_1$ and $N_2$).

\subsection{\label{sec:3.2}3QD scenario}
In the 3QD scenario, we consider three RHNs with a quasi-degenerate mass spectrum
\begin{equation}
M_I\simeq M_J\simeq M_K.
\end{equation}
As in the 2QD scenario, we consider only a single rotation $R_{IJ}(\omega)$ with a nonzero angle $\omega$. 
All three RHNs contribute to the light-neutrino mass matrix, while only two of them are responsible for leptogenesis.
The key difference, as illustrated in Fig.~\ref{fig:fig2}(b), lies in the role of the third RHN, $N_K$.
While the third RHN does not act as a source of the lepton asymmetry, it can still induce additional washout effects on the asymmetry generated by the other two RHNs (due to its mass proximity to the other two RHNs).
The $R_{IJ}(\omega)$ rotations and CP-phase assignments follow those introduced in Section~\ref{sec:3.1}.
For example, in the case of $R=R_{12}(\omega_3)$, the Yukawa structure derived above remains applicable. 
Since $H_{13}=H_{23}=0$, only the $N_1N_2$ pair provides a CP-asymmetry source.
Although $N_3$ does not contribute to the generation of CP asymmetry, it does not decouple from the leptogenesis dynamics. 
Its Yukawa couplings induce lepton-number-violating processes, which contribute to the washout of the lepton asymmetries generated through the $N_1N_2$ interference.

\section{\label{sec:4}Consequences for leptogenesis}
Now, we are ready to explore the leptogenesis consequences of the scenarios described in Section~\ref{sec:3}. 
Throughout the paper, the Python package \texttt{ULYSSES} is employed to scan the model parameter space and calculate the corresponding leptogenesis dynamics equations~\cite{Granelli:2020pim,ULYSSESv2,ULYSSESv3}. 
The parameter ranges for the numerical scans are set as follows:
\begin{equation}
\begin{alignedat}{3}
&10^{-1}\leq \frac{M}{\mathrm{GeV}}\leq 10^{5},
&\qquad&
10^{-15}\leq \frac{|\Delta M|}{M}\leq 10^{-4},
&\qquad&
0\leq\delta\leq 2\pi,
\\[6pt]
&10^{-3}\leq \frac{m_1}{\mathrm{eV}}\leq 10^{-1},
&\qquad&
-\frac{\pi}{2}\leq\omega\leq\frac{\pi}{2},
&\qquad&
0\leq\alpha\leq 2\pi,
\end{alignedat}
\end{equation}
where $M$ and $\Delta M/M$ represent the average mass and relative mass splitting of the leptogenesis-sourcing RHN pair, respectively, $m_1$ denotes the lightest neutrino mass, $\omega$ stands for the real $R$ rotation angle.

For each leptogenesis-sourcing RHN pair, we perform separate scans with the Dirac phase $\delta$ and the relevant Majorana phase $\alpha$ or combination as the sole source of CP violation.
To illustrate the dependence of the results on the RHN mass scale, we show the results for three benchmark values of $M$, namely $10\,\mathrm{GeV}$, $100\,\mathrm{GeV}$, and $1\,\mathrm{TeV}$.
Only parameter points that reproduce the observed baryon asymmetry within its $1\sigma$ range are retained.

\subsection{\label{sec:4.1}The results for 2QD scenario}
In the 2QD scenario, two RHNs have a small mass splitting while the remaining RHN is much heavier.
Any pair of the RHNs $N_1$, $N_2$, and $N_3$ is allowed to be quasi-degenerate.
Without loss of generality, we take a single real rotation $R_{IJ}(\omega)$.
The effective washout mass parameters and the corresponding decay widths are expressed as
\begin{equation}
\widetilde m_I = \frac{v^2 H_{II}}{M_I},
\qquad
\Gamma_I = \frac{M_I H_{II}}{8\pi}
         = \frac{M_I^2 \widetilde m_I}{8\pi v^2}.
\label{eq:pair-light-widths}
\end{equation}
In the following analysis, we discuss three distinct scenarios of leptogenesis-sourcing RHN pairs in detail. 
In each scenario, CP violation arises exclusively from the Dirac phase and the relevant Majorana phase or combination.

For any leptogenesis-sourcing RHN pair $N_I N_J$ with $I<J$, the mass splitting satisfies $|\Delta M_{IJ}|\ll M$.
Therefore, throughout this subsection, we neglect the quadratic
correction $(\Delta M_{IJ})^2/4$ in the numerators of the flavored CP asymmetries and use the approximation $M_I M_J=M^2-(\Delta M_{IJ})^2/4\simeq M^2$.

\subsubsection{The $N_1N_2$ pair}\label{sec:4.1.1}
For the real rotation $R_{12}(\omega_3)$, the mass spectrum of the leptogenesis-sourcing RHN pair $N_1N_2$ is parametrized as
\begin{equation}
 M_1=M-\frac{\Delta M_{12}}{2},\qquad M_2=M+\frac{\Delta M_{12}}{2},\qquad M_3\gg M.
 \label{eq:2qd-pair-spectrum}
\end{equation}
The form of the rotation matrix $R_{12}(\omega_3)$ and the three columns of the Yukawa matrix are given in Eq.~\eqref{eq:Rij}  and Eq.~\eqref{Yukawa}, respectively.
The effective washout masses and decay widths of three RHNs are explicitly given by
\begin{equation}
\begin{aligned}
\widetilde m_1&=m_1\cos^2\omega_3+m_2\sin^2\omega_3,
\qquad &\Gamma_1&=\frac{M_1^2}{8\pi v^2}\,
\bigl(m_1\cos^2\omega_3+m_2\sin^2\omega_3\bigr),\\
\widetilde m_2&=m_1\sin^2\omega_3+m_2\cos^2\omega_3,
\qquad &\Gamma_2&=\frac{M_2^2}{8\pi v^2}\,
\bigl(m_1\sin^2\omega_3+m_2\cos^2\omega_3\bigr),\\
\widetilde m_3&=m_3,
\qquad &\Gamma_3&=\frac{M_3^2}{8\pi v^2}\,m_3.
\end{aligned}
\label{eq:2qd-12-washout-widths}
\end{equation}
The off-diagonal elements of $H$ are same as Eq.~\eqref{H} and the imaginary part of the Yukawa coupling product is
\begin{equation}
\begin{aligned}
 &\operatorname{Im}(Y_{\alpha 1}^*Y_{\alpha 2})=\frac{\sqrt{M_1M_2m_1m_2}}{v^2}\operatorname{Im}(U_{\alpha 1}^*U_{\alpha 2}).
\end{aligned}
 \label{eq:pair-pmns-interference19}
\end{equation}
 When CP violation originates separately from the Dirac phase and the relevant Majorana phase or combination, the three flavor-specific PMNS interference factors have the explicit forms
 \begin{align}
& \left.\begin{pmatrix}\operatorname{Im}(U_{e1}^*U_{e2})\\ \operatorname{Im}(U_{\mu1}^*U_{\mu2})\\ \operatorname{Im}(U_{\tau1}^*U_{\tau2})\end{pmatrix}\right|_{\alpha=0}
 = \begin{pmatrix}0\\ s_{13}s_{23}c_{23}\\ -s_{13}s_{23}c_{23}\end{pmatrix}\sin\delta,\\
& \left.\begin{pmatrix}\operatorname{Im}(U_{e1}^*U_{e2})\\ \operatorname{Im}(U_{\mu1}^*U_{\mu2})\\ \operatorname{Im}(U_{\tau1}^*U_{\tau2})\end{pmatrix}\right|_{\delta=0}
 = \begin{pmatrix}c_{12}s_{12}c_{13}^2\\ -(s_{12}c_{23}+c_{12}s_{23}s_{13})(c_{12}c_{23}-s_{12}s_{23}s_{13})\\ -(s_{12}s_{23}-c_{12}c_{23}s_{13})(c_{12}s_{23}+s_{12}c_{23}s_{13})\end{pmatrix}
 \sin\!\frac{\alpha_{21}}{2}. \label{eq:pair-phase-factors}
\end{align}

In the Dirac-phase scan, we set $\alpha_{21}=\alpha_{31}=0$
and vary $\delta$, obtaining the following expressions for the
flavored CP asymmetries associated with the leptogenesis-sourcing
RHN pair $N_1N_2$,
\begin{align}
 \epsilon_{e1}^{(\delta)}&=0,\nonumber\\[2pt]
 \epsilon_{\mu1}^{(\delta)}&\simeq -\frac{(m_2-m_1)\sqrt{m_1m_2}\sin(2\omega_3)}{4\pi v^2\widetilde m_1}\,\frac{M^2\,\Delta M_{12}}{4(\Delta M_{12})^2+\Gamma_2^2}\,s_{13}s_{23}c_{23}\,\sin\delta,\nonumber\\[2pt]
 \epsilon_{\tau1}^{(\delta)}&\simeq \frac{(m_2-m_1)\sqrt{m_1m_2}\sin(2\omega_3)}{4\pi v^2\widetilde m_1}\,\frac{M^2\,\Delta M_{12}}{4(\Delta M_{12})^2+\Gamma_2^2}\,s_{13}s_{23}c_{23}\,\sin\delta . \label{eq:pair-flavored-epsilons}
\end{align}

In the Majorana-phase scan, we set $\delta=\alpha_{31}=0$
and vary $\alpha_{21}$. The corresponding flavored CP
asymmetries are given by
\begin{align}
 \epsilon_{e1}^{(\alpha_{21})}&\simeq -\frac{(m_2-m_1)\sqrt{m_1m_2}\sin(2\omega_3)}{4\pi v^2\widetilde m_1}\,\frac{M^2\,\Delta M_{12}}{4(\Delta M_{12})^2+\Gamma_2^2}\,c_{12}s_{12}c_{13}^2\,\sin\!\frac{\alpha_{21}}{2},\nonumber\\[2pt]
 \epsilon_{\mu1}^{(\alpha_{21})}&\simeq \frac{(m_2-m_1)\sqrt{m_1m_2}\sin(2\omega_3)}{4\pi v^2\widetilde m_1}\,\frac{M^2\,\Delta M_{12}}{4(\Delta M_{12})^2+\Gamma_2^2}\nonumber\\*
  &\quad{}\times (s_{12}c_{23}+c_{12}s_{23}s_{13})(c_{12}c_{23}-s_{12}s_{23}s_{13})\,\sin\!\frac{\alpha_{21}}{2},\nonumber\\[2pt]
 \epsilon_{\tau1}^{(\alpha_{21})}&\simeq \frac{(m_2-m_1)\sqrt{m_1m_2}\sin(2\omega_3)}{4\pi v^2\widetilde m_1}\,\frac{M^2\,\Delta M_{12}}{4(\Delta M_{12})^2+\Gamma_2^2}\nonumber\\*
  &\quad{}\times (s_{12}s_{23}-c_{12}c_{23}s_{13})(c_{12}s_{23}+s_{12}c_{23}s_{13})\,\sin\!\frac{\alpha_{21}}{2} . \label{eq:2qd-12-maj-1}
\end{align}
In both cases, the expressions for $\epsilon_{\alpha 2}$ can be obtained from those for $\epsilon_{\alpha 1}$ by making the substitutions $\widetilde m_1\to\widetilde m_2$ and $\Gamma_2\to\Gamma_1$.

For the RHNs $N_1$ and $N_2$, the decay CP asymmetries sum to zero over the three lepton flavors, as a direct result of $R$ being real. 
The interference terms involving $N_3$ vanish, so its decay CP asymmetry is zero in each flavor.
Consequently, the following relations hold 
\begin{equation}
\begin{aligned}
 &\epsilon_{e1}+\epsilon_{\mu1}+\epsilon_{\tau1}=0,\\
 &\epsilon_{e2}+\epsilon_{\mu2}+\epsilon_{\tau2}=0,\\
 &\epsilon_{e3}=\epsilon_{\mu3}=\epsilon_{\tau3}=0.
\end{aligned}
 \label{eq:pair-flavor-sum}
\end{equation}
The electron-flavor source vanishes throughout the Dirac-phase scan, since $U_{e1}^{*}U_{e2}=c_{12}s_{12}c_{13}^2$ is real for $\alpha_{21}=0$.
The muon and tau sources have equal magnitudes and opposite signs for each decaying RHN, so their different washout strengths are essential in this case.
In the 2QD scenario, $N_3$ is much heavier than the leptogenesis-sourcing pair $N_1N_2$. 
Its contribution to washout is therefore negligible, and it is omitted from the leptogenesis dynamics.

\subsubsection{\label{sec:4.12}The $N_1N_3$ pair}
We next consider the leptogenesis-sourcing RHN pair $N_1N_3$ with the real rotation
$R_{13}(\omega_2)$ given in Eq.~\eqref{eq:Rij}.
In this case, $N_1$ and $N_3$ are quasi-degenerate, while $N_2$ is much heavier. The corresponding RHN mass spectrum is parametrized as
\begin{equation}
 M_1=M-\frac{\Delta M_{13}}{2},\qquad M_3=M+\frac{\Delta M_{13}}{2},\qquad M_2\gg M.
 \label{eq:2qd-pair-spectrum2}
\end{equation}
In this scenario, the three Yukawa columns are as follows:
\begin{equation}
\begin{aligned}
 Y_{\alpha 1}&=\frac{i\sqrt{M_1}}{v}\left(\sqrt{m_1}U_{\alpha 1}\cos\omega_2+\sqrt{m_3}U_{\alpha 3}\sin\omega_2\right),\\
 Y_{\alpha 3}&=\frac{i\sqrt{M_3}}{v}\left(-\sqrt{m_1}U_{\alpha 1}\sin\omega_2+\sqrt{m_3}U_{\alpha 3}\cos\omega_2\right),\\
 Y_{\alpha 2}&=\frac{i\sqrt{M_2m_2}}{v}\,U_{\alpha 2}.
\end{aligned}
\label{YN1N3}
\end{equation}
The effective washout masses and decay widths are 
\begin{equation}
\begin{aligned}
\widetilde m_1&=m_1\cos^2\omega_2+m_3\sin^2\omega_2,
\qquad&\Gamma_1&=\frac{M_1^2}{8\pi v^2}\,
\bigl(m_1\cos^2\omega_2+m_3\sin^2\omega_2\bigr),\\
\widetilde m_3&=m_1\sin^2\omega_2+m_3\cos^2\omega_2,
\qquad &\Gamma_3&=\frac{M_3^2}{8\pi v^2}\,
\bigl(m_1\sin^2\omega_2+m_3\cos^2\omega_2\bigr),\\
\widetilde m_2&=m_2,
\qquad &\Gamma_2&=\frac{M_2^2}{8\pi v^2}\,m_2.
\end{aligned}
\label{eq:2qd-13-washout-widths}
\end{equation}
For the real rotation $R_{13}(\omega_2)$, the only nonvanishing
off-diagonal elements of $H$ are
\begin{equation}
 H_{13}=H_{31}
 =\frac{\sqrt{M_1M_3}}{2v^2}(m_3-m_1)\sin(2\omega_2).
\end{equation}
The corresponding CP-violating interference term can be
expressed in terms of the PMNS matrix elements as
\begin{equation}
 \operatorname{Im}(Y_{\alpha 1}^*Y_{\alpha 3})
 =\frac{\sqrt{M_1M_3m_1m_3}}{v^2}
 \operatorname{Im}(U_{\alpha 1}^*U_{\alpha 3}).
 \label{HN1N3}
\end{equation}
For the Dirac-phase and Majorana-phase scans, the corresponding three flavor-specific PMNS interference factors are given by
\begin{align}
 &\left.\begin{pmatrix}\operatorname{Im}(U_{e1}^*U_{e3})\\ \operatorname{Im}(U_{\mu1}^*U_{\mu3})\\ \operatorname{Im}(U_{\tau1}^*U_{\tau3})\end{pmatrix}\right|_{\alpha=0}
 = \begin{pmatrix}-c_{12}c_{13}s_{13}\\ c_{12}c_{13}s_{13}s_{23}^2\\ c_{12}c_{13}s_{13}c_{23}^2\end{pmatrix}\sin\delta,\\
 &\left.\begin{pmatrix}\operatorname{Im}(U_{e1}^*U_{e3})\\ \operatorname{Im}(U_{\mu1}^*U_{\mu3})\\ \operatorname{Im}(U_{\tau1}^*U_{\tau3})\end{pmatrix}\right|_{\delta=0}
= \begin{pmatrix}c_{12}c_{13}s_{13}\\ -(s_{12}c_{23}+c_{12}s_{23}s_{13})s_{23}c_{13}\\ (s_{12}s_{23}-c_{12}c_{23}s_{13})c_{23}c_{13}\end{pmatrix}
 \sin\!\frac{\alpha_{31}}{2}. \label{eq:phase-explicit-13}
\end{align}

In the Dirac-phase scan, we set $\alpha_{21}=\alpha_{31}=0$ and obtain the following expressions of CP asymmetries for $N_1$,
\begin{align}
 \epsilon_{e1}^{(\delta)}&\simeq \frac{(m_3-m_1)\sqrt{m_1m_3}\sin(2\omega_2)}{4\pi v^2\widetilde m_1}\,\frac{M^2\,\Delta M_{13}}{4(\Delta M_{13})^2+\Gamma_3^2}\,c_{12}c_{13}s_{13}\,\sin\delta,\nonumber\\[2pt]
 \epsilon_{\mu1}^{(\delta)}&\simeq -\frac{(m_3-m_1)\sqrt{m_1m_3}\sin(2\omega_2)}{4\pi v^2\widetilde m_1}\,\frac{M^2\,\Delta M_{13}}{4(\Delta M_{13})^2+\Gamma_3^2}\,c_{12}c_{13}s_{13}s_{23}^2\,\sin\delta,\nonumber\\[2pt]
 \epsilon_{\tau1}^{(\delta)}&\simeq -\frac{(m_3-m_1)\sqrt{m_1m_3}\sin(2\omega_2)}{4\pi v^2\widetilde m_1}\,\frac{M^2\,\Delta M_{13}}{4(\Delta M_{13})^2+\Gamma_3^2}\,c_{12}c_{13}s_{13}c_{23}^2\,\sin\delta . \label{eq:2qd-13-delta-1}
\end{align}

In the Majorana-phase scan we set $\delta=\alpha_{21}=0$ and vary $\alpha_{31}$. 
The results are given by
\begin{align}
 \epsilon_{e1}^{(\alpha_{31})}&\simeq -\frac{(m_3-m_1)\sqrt{m_1m_3}\sin(2\omega_2)}{4\pi v^2\widetilde m_1}\,\frac{M^2\,\Delta M_{13}}{4(\Delta M_{13})^2+\Gamma_3^2}\,c_{12}c_{13}s_{13}\,\sin\!\frac{\alpha_{31}}{2},\nonumber\\[2pt]
 \epsilon_{\mu1}^{(\alpha_{31})}&\simeq \frac{(m_3-m_1)\sqrt{m_1m_3}\sin(2\omega_2)}{4\pi v^2\widetilde m_1}\,\frac{M^2\,\Delta M_{13}}{4(\Delta M_{13})^2+\Gamma_3^2}\nonumber\\*
  &\quad{}\times (s_{12}c_{23}+c_{12}s_{23}s_{13})s_{23}c_{13}\,\sin\!\frac{\alpha_{31}}{2},\nonumber\\[2pt]
 \epsilon_{\tau1}^{(\alpha_{31})}&\simeq -\frac{(m_3-m_1)\sqrt{m_1m_3}\sin(2\omega_2)}{4\pi v^2\widetilde m_1}\,\frac{M^2\,\Delta M_{13}}{4(\Delta M_{13})^2+\Gamma_3^2}\nonumber\\*
  &\quad{}\times (s_{12}s_{23}-c_{12}c_{23}s_{13})c_{23}c_{13}\,\sin\!\frac{\alpha_{31}}{2} . \label{eq:2qd-13-maj-1}
\end{align}
In both cases, the expressions for $\epsilon_{\alpha 3}$ can be obtained from those for $\epsilon_{\alpha 1}$ by making the substitutions $\widetilde m_1\to\widetilde m_3$ and $\Gamma_3\to\Gamma_1$.

As in the $N_1N_2$ case, the flavored CP asymmetries sum to zero for each member of the quasi-degenerate RHN pair.
A distinctive feature of the $N_1N_3$ case is that all three flavored CP asymmetries can be nonzero even when CP violation originates solely from the Dirac phase.
In particular, the electron flavor asymmetry is compensated by the muon and tau flavor asymmetries, whose relative magnitudes are governed by $\theta_{23}$.
Since $H_{12}=H_{23}=0$, $N_2$ does not contribute to the generation of the lepton asymmetry. Its washout effects are also negligible owing to its much larger mass.

\subsubsection{\label{4.1.3}The $N_2N_3$ pair}
Finally, we consider the case in which $N_2$ and $N_3$ are quasi-degenerate and $N_1$ is much heavier. 
We parametrize the RHN mass spectrum as
\begin{equation}
 M_2=M-\frac{\Delta M_{23}}{2},\qquad M_3=M+\frac{\Delta M_{23}}{2},\qquad M_1\gg M.
\end{equation}
For the real rotation $R_{23}(\omega_1)$ in Eq.~\eqref{eq:Rij},
the Yukawa couplings are
\begin{equation}
\begin{aligned}
 Y_{\alpha 2}&=\frac{i\sqrt{M_2}}{v}\left(\sqrt{m_2}U_{\alpha 2}\cos\omega_1+\sqrt{m_3}U_{\alpha 3}\sin\omega_1\right),\\
 Y_{\alpha 3}&=\frac{i\sqrt{M_3}}{v}\left(-\sqrt{m_2}U_{\alpha 2}\sin\omega_1+\sqrt{m_3}U_{\alpha 3}\cos\omega_1\right),\\
 Y_{\alpha 1}&=\frac{i\sqrt{M_1m_1}}{v}\,U_{\alpha 1}.
\end{aligned}
\label{YN2N3}
\end{equation}
Substituting the diagonal elements of $H=Y^\dagger Y$ into
Eq.~\eqref{eq:pair-light-widths}, we obtain the effective
washout masses and the corresponding decay widths
\begin{equation}
\begin{aligned}
\widetilde m_2&=m_2\cos^2\omega_1+m_3\sin^2\omega_1,
\qquad&\Gamma_2&=\frac{M_2^2}{8\pi v^2}\,
\bigl(m_2\cos^2\omega_1+m_3\sin^2\omega_1\bigr),\\
\widetilde m_3&=m_2\sin^2\omega_1+m_3\cos^2\omega_1,
\qquad &\Gamma_3&=\frac{M_3^2}{8\pi v^2}\,
\bigl(m_2\sin^2\omega_1+m_3\cos^2\omega_1\bigr),\\
\widetilde m_1&=m_1,
\qquad&\Gamma_1&=\frac{M_1^2}{8\pi v^2}\,m_1.
\end{aligned}
\label{eq:2qd-23-washout-widths}
\end{equation}
Turning to the CP asymmetries, we note that the first column
of $Y$ is orthogonal to the other two. Consequently, only the
$N_2N_3$ pair contributes to the CP-violating interference.
The off-diagonal elements of $H$ and the relevant interference
term are explicitly given by
\begin{equation}
\begin{aligned}
 &H_{23}=H_{32}
 =\frac{\sqrt{M_2M_3}}{2v^2}(m_3-m_2)\sin(2\omega_1),\\
 &H_{21}=H_{12}=H_{31}=H_{13}=0,\\
 &\operatorname{Im}(Y_{\alpha 2}^*Y_{\alpha 3})
 =\frac{\sqrt{M_2M_3m_2m_3}}{v^2}
 \operatorname{Im}(U_{\alpha 2}^*U_{\alpha 3}).
\end{aligned}
\label{H23}
\end{equation}
For the leptogenesis-sourcing RHN pair $N_2N_3$, the Majorana phases enter the interference term only through their difference $\alpha_{31}-\alpha_{21}$.
Evaluating the PMNS interference factors first for the Dirac-phase
scan and then for the Majorana-phase scan, we obtain
\begin{align}
 &\left.\begin{pmatrix}\operatorname{Im}(U_{e2}^*U_{e3})\\ \operatorname{Im}(U_{\mu2}^*U_{\mu3})\\ \operatorname{Im}(U_{\tau2}^*U_{\tau3})\end{pmatrix}\right|_{\alpha=0}
 = \begin{pmatrix}-s_{12}c_{13}s_{13}\\ s_{12}c_{13}s_{13}s_{23}^2\\ s_{12}c_{13}s_{13}c_{23}^2\end{pmatrix}\sin\delta,\\
 &\left.\begin{pmatrix}\operatorname{Im}(U_{e2}^*U_{e3})\\ \operatorname{Im}(U_{\mu2}^*U_{\mu3})\\ \operatorname{Im}(U_{\tau2}^*U_{\tau3})\end{pmatrix}\right|_{\delta=0}
 = \begin{pmatrix}s_{12}c_{13}s_{13}\\ (c_{12}c_{23}-s_{12}s_{23}s_{13})s_{23}c_{13}\\ -(c_{12}s_{23}+s_{12}c_{23}s_{13})c_{23}c_{13}\end{pmatrix}
 \sin\!\left(\frac{\alpha_{31}-\alpha_{21}}{2}\right). \label{eq:phase-explicit-23}
\end{align}

In the Dirac-phase scan we set $\alpha_{21}=\alpha_{31}=0$ and obtain the following CP asymmetries for $N_2$
\begin{align}
 \epsilon_{e2}^{(\delta)}&\simeq \frac{(m_3-m_2)\sqrt{m_2m_3}\sin(2\omega_1)}{4\pi v^2\widetilde m_2}\,\frac{M^2\,\Delta M_{23}}{4(\Delta M_{23})^2+\Gamma_3^2}\,s_{12}c_{13}s_{13}\,\sin\delta,\nonumber\\[2pt]
 \epsilon_{\mu2}^{(\delta)}&\simeq -\frac{(m_3-m_2)\sqrt{m_2m_3}\sin(2\omega_1)}{4\pi v^2\widetilde m_2}\,\frac{M^2\,\Delta M_{23}}{4(\Delta M_{23})^2+\Gamma_3^2}\,s_{12}c_{13}s_{13}s_{23}^2\,\sin\delta,\nonumber\\[2pt]
 \epsilon_{\tau2}^{(\delta)}&\simeq -\frac{(m_3-m_2)\sqrt{m_2m_3}\sin(2\omega_1)}{4\pi v^2\widetilde m_2}\,\frac{M^2\,\Delta M_{23}}{4(\Delta M_{23})^2+\Gamma_3^2}\,s_{12}c_{13}s_{13}c_{23}^2\,\sin\delta . \label{eq:2qd-23-delta-2}
\end{align}

In the Majorana-phase scan we set $\delta=0$ and vary $\alpha_{31}-\alpha_{21}$, 
\begin{align}
 \epsilon_{e2}^{(\alpha_{31}-\alpha_{21})}&\simeq -\frac{(m_3-m_2)\sqrt{m_2m_3}\sin(2\omega_1)}{4\pi v^2\widetilde m_2}\,\frac{M^2\,\Delta M_{23}}{4(\Delta M_{23})^2+\Gamma_3^2}\nonumber\\*
  &\quad{}\times s_{12}c_{13}s_{13}\,\sin\!\left(\frac{\alpha_{31}-\alpha_{21}}{2}\right),\nonumber\\[2pt]
 \epsilon_{\mu2}^{(\alpha_{31}-\alpha_{21})}&\simeq -\frac{(m_3-m_2)\sqrt{m_2m_3}\sin(2\omega_1)}{4\pi v^2\widetilde m_2}\,\frac{M^2\,\Delta M_{23}}{4(\Delta M_{23})^2+\Gamma_3^2}\nonumber\\*
  &\quad{}\times (c_{12}c_{23}-s_{12}s_{23}s_{13})s_{23}c_{13}\,\sin\!\left(\frac{\alpha_{31}-\alpha_{21}}{2}\right),\nonumber\\[2pt]
 \epsilon_{\tau2}^{(\alpha_{31}-\alpha_{21})}&\simeq \frac{(m_3-m_2)\sqrt{m_2m_3}\sin(2\omega_1)}{4\pi v^2\widetilde m_2}\,\frac{M^2\,\Delta M_{23}}{4(\Delta M_{23})^2+\Gamma_3^2}\nonumber\\*
  &\quad{}\times (c_{12}s_{23}+s_{12}c_{23}s_{13})c_{23}c_{13}\,\sin\!\left(\frac{\alpha_{31}-\alpha_{21}}{2}\right) . \label{eq:2qd-23-maj-2}
\end{align}
The expressions for $\epsilon_{\alpha 3}$ in both phase scans follow from those for $\epsilon_{\alpha 2}$ under the substitutions $\widetilde m_2\to\widetilde m_3$ and $\Gamma_3\to\Gamma_2$.

A comparison of Eqs.~\eqref{eq:2qd-13-delta-1} and~\eqref{eq:2qd-23-delta-2} reveals that the leptogenesis-sourcing RHN pairs $N_2N_3$ and $N_1N_3$ exhibit the same flavor pattern when CP violation originates solely from the Dirac phase.
Specifically, the flavored CP asymmetries satisfy
$\epsilon_{e I}^{(\delta)} :\epsilon_{\mu I}^{(\delta)} :\epsilon_{\tau I}^{(\delta)}= 1 : (-s_{23}^2) : (-c_{23}^2$).

\subsubsection{\label{4.1.4}Numerical results}
For all leptogenesis-sourcing RHN pairs, the flavored CP asymmetries sum to zero for each decaying RHN, $\sum_{\alpha=e,\mu,\tau}\epsilon_{\alpha I}=0$.
Nevertheless, flavor-dependent washout effects can lead to a nonzero final $B-L$ asymmetry.
To test whether this mechanism can reproduce the observed baryon
asymmetry, we solve the dynamics equations for each leptogenesis-sourcing RHN pair at three benchmark RHN masses.

\begin{figure*}[htbp]
 \centering
 \includegraphics[width=\textwidth]{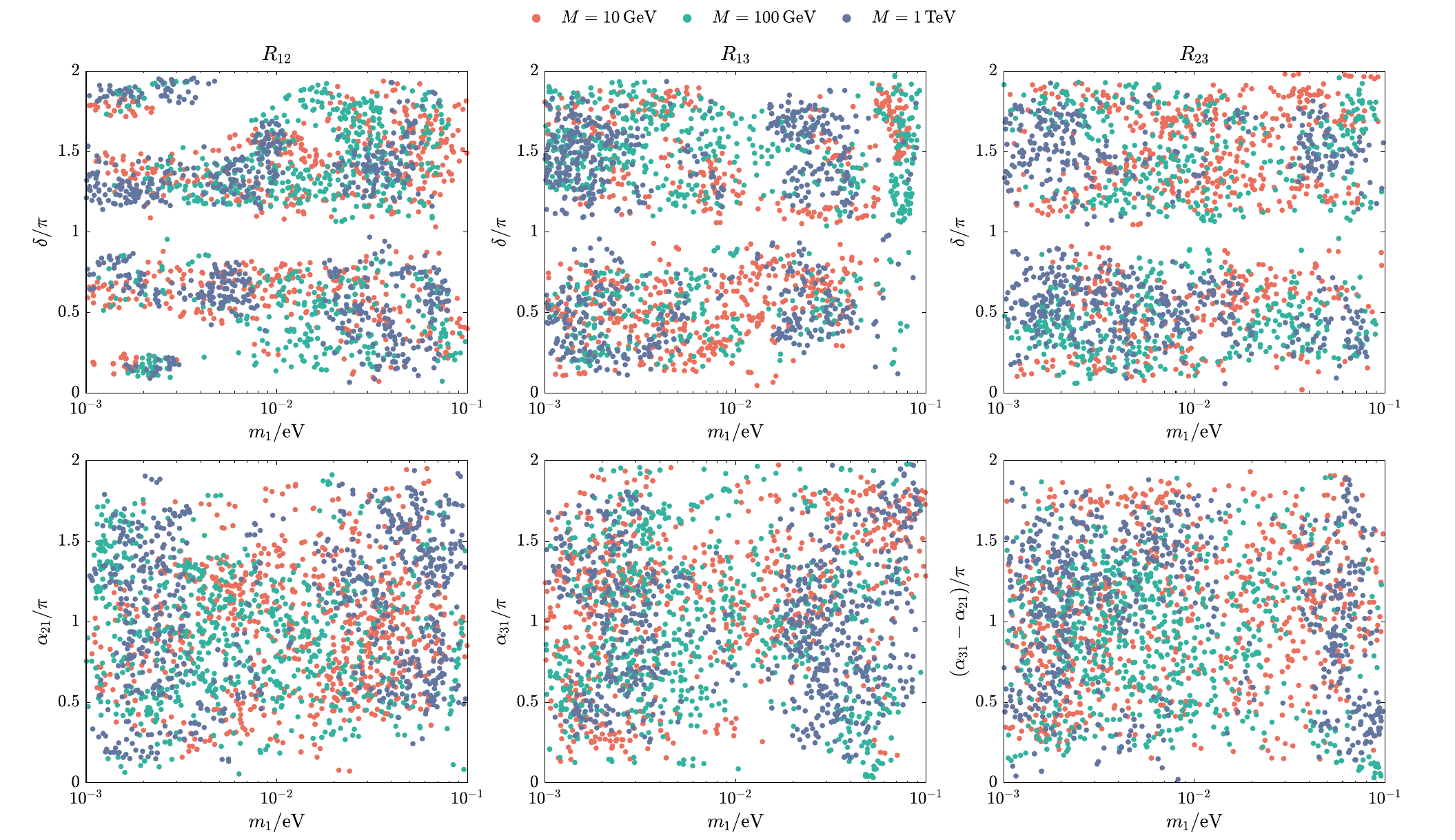}
 \caption{Parameter points reproducing the observed baryon asymmetry within its $1\sigma$ interval in the $2$QD scenario.
 Red, green, and blue points correspond to $M=10\,\mathrm{GeV}$, $100\,\mathrm{GeV}$, and $1\,\mathrm{TeV}$, respectively.
 From left to right, the columns correspond to the $N_1N_2$, $N_1N_3$, and $N_2N_3$ pairings.
 The upper and lower rows show the $(m_1,\delta/\pi)$ and $(m_1,\alpha/\pi)$ projections for the Dirac-phase and Majorana-phase scans, respectively.
 Here $\alpha=\alpha_{21}$, $\alpha_{31}$, and $\alpha_{31}-\alpha_{21}$ for the three columns, respectively; all other independent CP phases are fixed to zero.}
 \label{fig:fig3}
\end{figure*}

As shown in Fig.~\ref{fig:fig3}, all leptogenesis-sourcing RHN pairs can achieve successful leptogenesis at each benchmark RHN mass.
This holds for both the Dirac-phase and Majorana-phase scans.
For $10^{-3}\leq m_1/\mathrm{eV}\leq 10^{-1}$, the distribution of viable points depends on the source of CP violation.
In the Dirac-phase scans, viable points populate broad regions on both sides of $\delta=\pi$, with a pronounced depletion near this CP-conserving value.
In comparison, viable points occur near $\alpha=\pi$ in the Majorana-phase scans.
These features are consistent with Eqs.~\eqref{eq:pair-phase-factors} and \eqref{eq:pair-flavored-epsilons}: the Dirac-only CP source vanishes at $\delta=\pi$, whereas the Majorana-only phase factor $\sin(\alpha/2)$ remains nonzero at $\alpha=\pi$.

The distribution of viable points also depends on the RHN pair and the RHN mass scale.
In the Dirac-phase scan, the $N_1N_2$ pair exhibits two distinct clusters of viable points near $\delta/\pi\simeq0.2$ and $1.8$ at small $m_1$.
These features are less pronounced for the leptogenesis-sourcing RHN pairs $N_1N_3$ and $N_2N_3$.
Moreover, the viable regions for the three benchmark masses overlap considerably in both phase scans.

\subsection{\label{sec:4.2}The results for 3QD scenario}
Compared to the $2$QD scenario, the $3$QD scenario represents a distinct situation, where the third RHN is not completely decoupled from the  leptogenesis dynamics.
In the $3$QD scenario, we
impose the mass ordering $M_1<M_2<M_3$ and parametrize the mass spectrum as
\begin{equation}
 M_1=M-\Delta M,\qquad M_2=M,\qquad M_3=M+\Delta M,
 \label{eq:3qd-mass-spectrum}
\end{equation}
where $\Delta M$ denotes the mass difference between two adjacent RHNs, and $\Delta M \ll M$.
This uniform parametrization is adopted for simplicity. It is justified because the leptogenesis results depend predominantly on the mass splitting within the leptogenesis-sourcing RHN pair, while being largely insensitive to the mass difference between the third RHN and this pair.
For a single real rotation $R_{IJ}(\omega)$, the RHN pair $N_IN_J$ remains the sole source of the CP-violating interference that drives leptogenesis, as discussed in Section~\ref{sec:3.2}.
The PMNS interference factors in Section~\ref{sec:4.1} therefore also describe the phase dependence of the leptogenesis-sourcing RHN pairs in this scenario.
In the 3QD scenario, the relevant expressions for flavored CP asymmetries are the same as those in the 2QD scenario.

The main difference between the two scenarios lies in the washout effects.
In the 3QD scenario, the third RHN is nearly degenerate with the leptogenesis-sourcing RHN pair.
Although it does not generate CP asymmetries, it can contribute to the washout of the lepton asymmetries generated by the quasi-degenerate RHN pair.
We consider this additional washout in the leptogenesis dynamics.
To facilitate a direct comparison between the two scenarios, we adopt the same benchmark RHN masses and CP phase choices.

\begin{figure*}[htbp]
 \centering
 \includegraphics[width=1\textwidth]{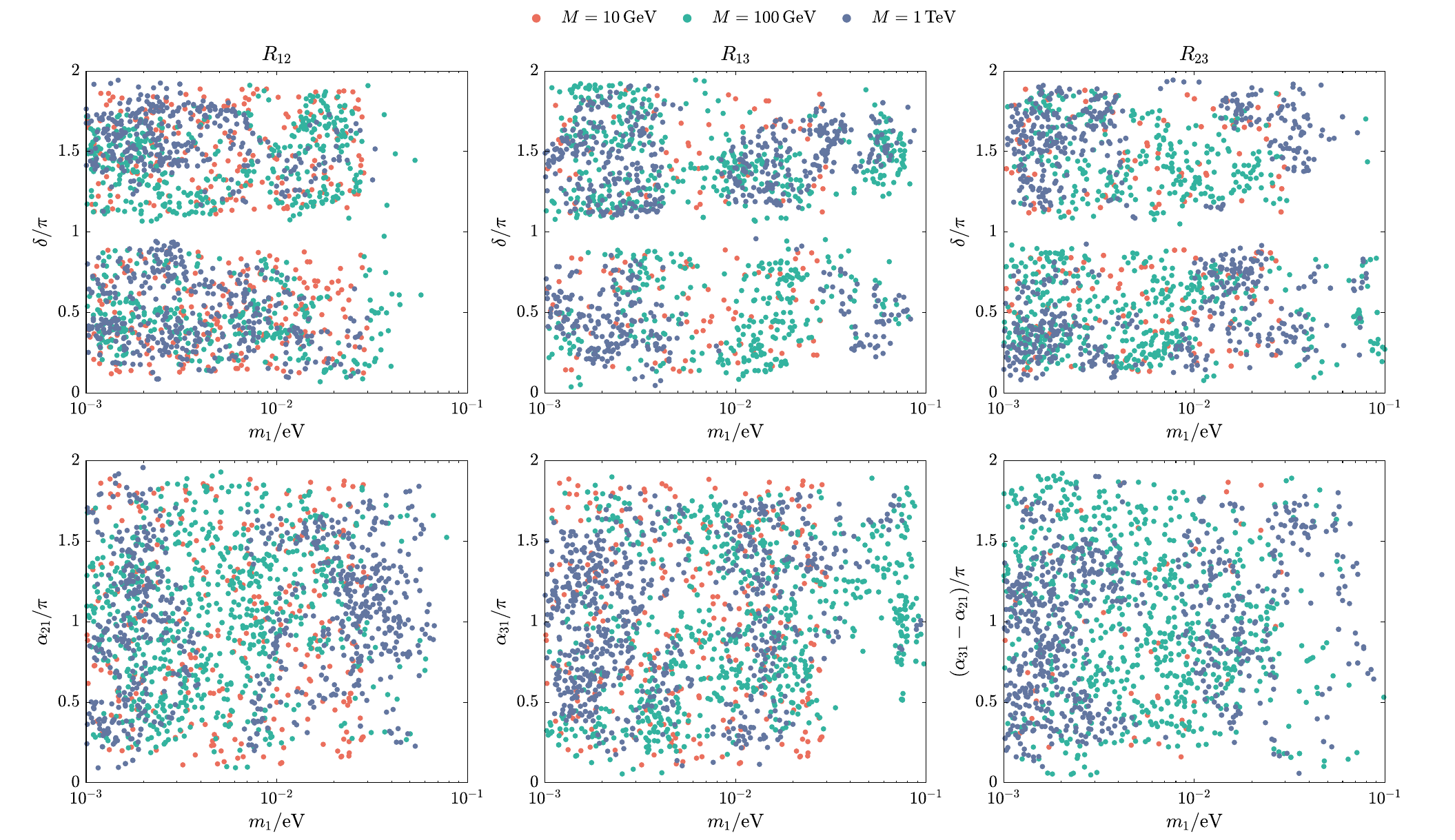}
 \caption{Same as Fig.~\ref{fig:fig3}, but for 3QD scenario.}
 \label{fig:fig4}
\end{figure*}

As shown in Fig.~\ref{fig:fig4}, successful leptogenesis is possible for different leptogenesis-sourcing RHN pairs in the 3QD scenario.
Similar to the 2QD scenario, viable points appear on both sides of $\delta=\pi$ in the Dirac-phase scans and near $\alpha=\pi$
in the Majorana-phase scans.
However, the distribution of viable points differs between the
two scenarios.
Overall, the $3$QD points are more restricted in this plane than the $2$QD points, and for some RHN pairs, the viable points are sparser at larger $m_1$. 
For example, in $N_1N_2$ and $N_2N_3$ cases, the fraction of viable points with $m_1>0.05\,\mathrm{eV}$ is smaller in the 3QD scenario than in the 2QD scenario.
This feature is observed in both the Dirac-phase and Majorana-phase scans.

This difference may be attributed to the additional washout induced by the third RHN in the 3QD scenario.
For a single real rotation $R_{IJ}$, the effective washout mass of the remaining RHN $N_K$ is given by $\widetilde m_k=m_k$, where $m_k$ denotes the corresponding light-neutrino mass.
For NO, all three light-neutrino masses increase with $m_1$.
Thus, at fixed RHN masses, the washout induced by $N_K$ tends to become stronger as $m_1$ increases.

Despite these differences, the viable regions of the two scenarios overlap considerably in both phase scans.
Therefore, in Section~\ref{sec:5}, we investigate whether neutrinoless double-beta decay together with the strength and flavor composition of active-sterile neutrino mixing can help distinguish the two scenarios.

\section{\label{sec:5}Phenomenological implications}

\subsection{\label{sec:5.1}Neutrinoless double-beta decay}
In the seesaw mechanism, the active neutrinos acquire Majorana masses, thereby violating total lepton number~\cite{Asaka:2018hyk}. 
A particularly important lepton-number-violating process is neutrinoless double-beta decay, $(A,Z)\to(A,Z+2)+2e^-$~\cite{Pas:2015eia}.
The contribution of active neutrinos to this process is directly controlled by 
\begin{equation}
m_{\beta\beta}
=\left|\sum_{i=1}^{3}m_iU_{ei}^{2}\right|.
\end{equation}
Throughout the analysis, we neglect the contribution mediated by heavy neutrinos. 
This treatment is well justified in the considered parameter regions, where the heavy neutrino masses are larger than the typical nuclear momentum transfer of the process and the strictly real $R$ matrix does not induce an enhanced active-sterile neutrino mixing.

Taking the leptogenesis-sourcing RHN pair $N_1N_2$ as an illustrative example, the effective mass governing neutrinoless double-beta decay has the same form for the two RHN mass patterns considered above. 
When CP violation originates exclusively from the Dirac phase of the $U_{\mathrm{PMNS}}$ matrix, we set the Majorana phases to their CP-conserving values,
$\alpha_{21}=\alpha_{31}=0$. 
The effective mass in this case becomes
\begin{equation}
m_{ {\beta\beta}}
=\left|m_1c_{12}^{2}c_{13}^{2}+m_2s_{12}^{2}c_{13}^{2}+m_3s_{13}^{2}e^{-2i\delta}\right|.
\end{equation}
Conversely, when CP violation arises only from the Majorana phases, the Dirac phase is fixed at a CP-conserving value, $\delta=0$.
The effective mass is then given by
\begin{equation}
m_{{\beta\beta}}=\left|m_1c_{12}^{2}c_{13}^{2}+m_2s_{12}^{2}c_{13}^{2}e^{i\alpha_{21}}+m_3s_{13}^{2}e^{i\alpha_{31}}\right|.
\end{equation}

\begin{figure*}[htpb]
\begin{center}
\includegraphics[width=1\textwidth]{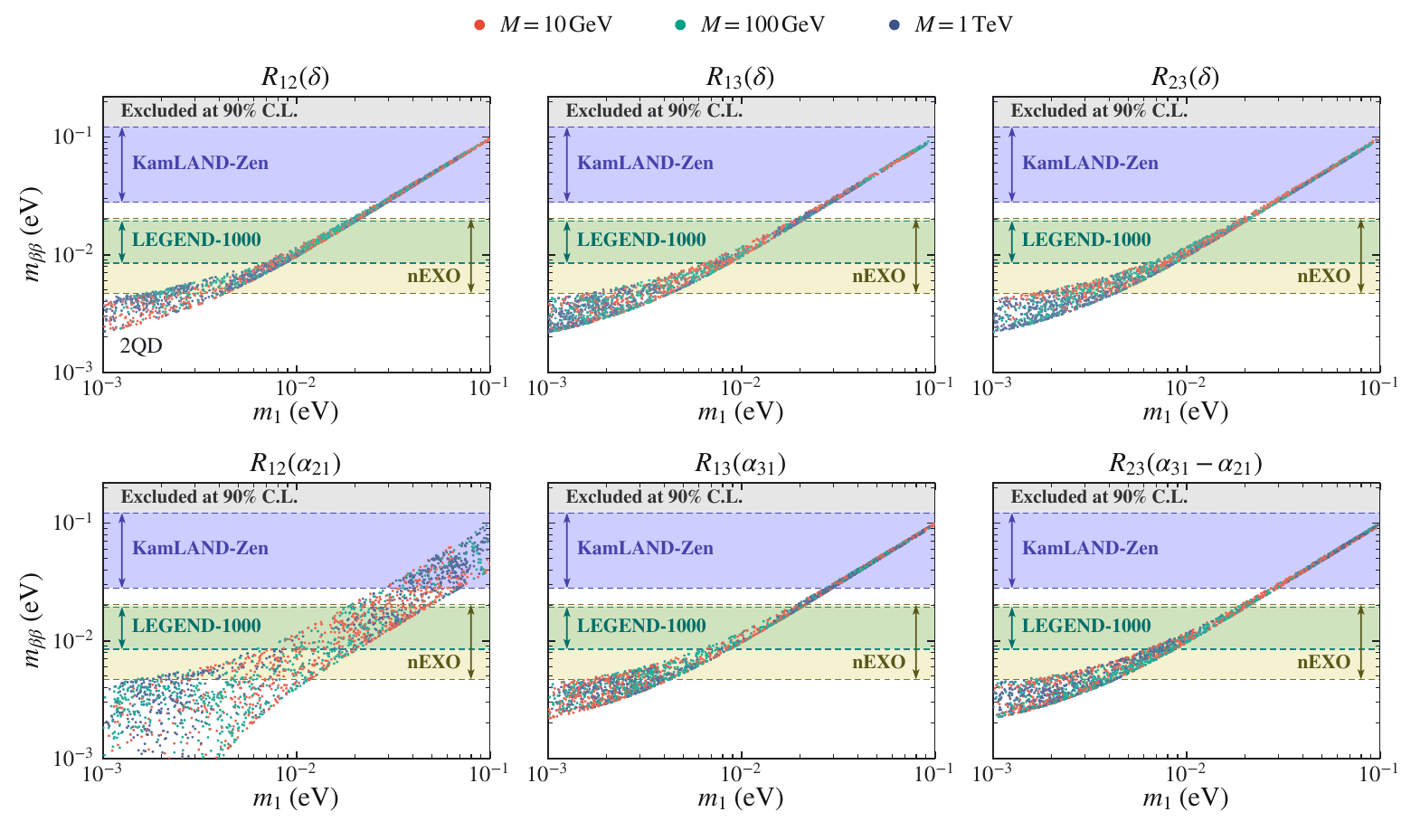}
\caption{\label{fig:fig5}Predictions for $m_{\beta\beta}$ from parameter points that reproduce the observed baryon asymmetry within its $1\sigma$ range for the three leptogenesis-sourcing RHN pairs. 
The panels show $m_{\beta\beta}$ as a function of the lightest neutrino mass $m_1$, where the columns of panels from left to right correspond to the three leptogenesis-sourcing RHN pairs $N_1N_2$, $N_1N_3$, and $N_2N_3$, respectively. The upper and lower panels display the results with CP violation arising exclusively from the Dirac phase and the relevant Majorana phase, respectively.}
\end{center}
\end{figure*}

\begin{figure*}[htpb]
\begin{center}
\includegraphics[width=1\textwidth]{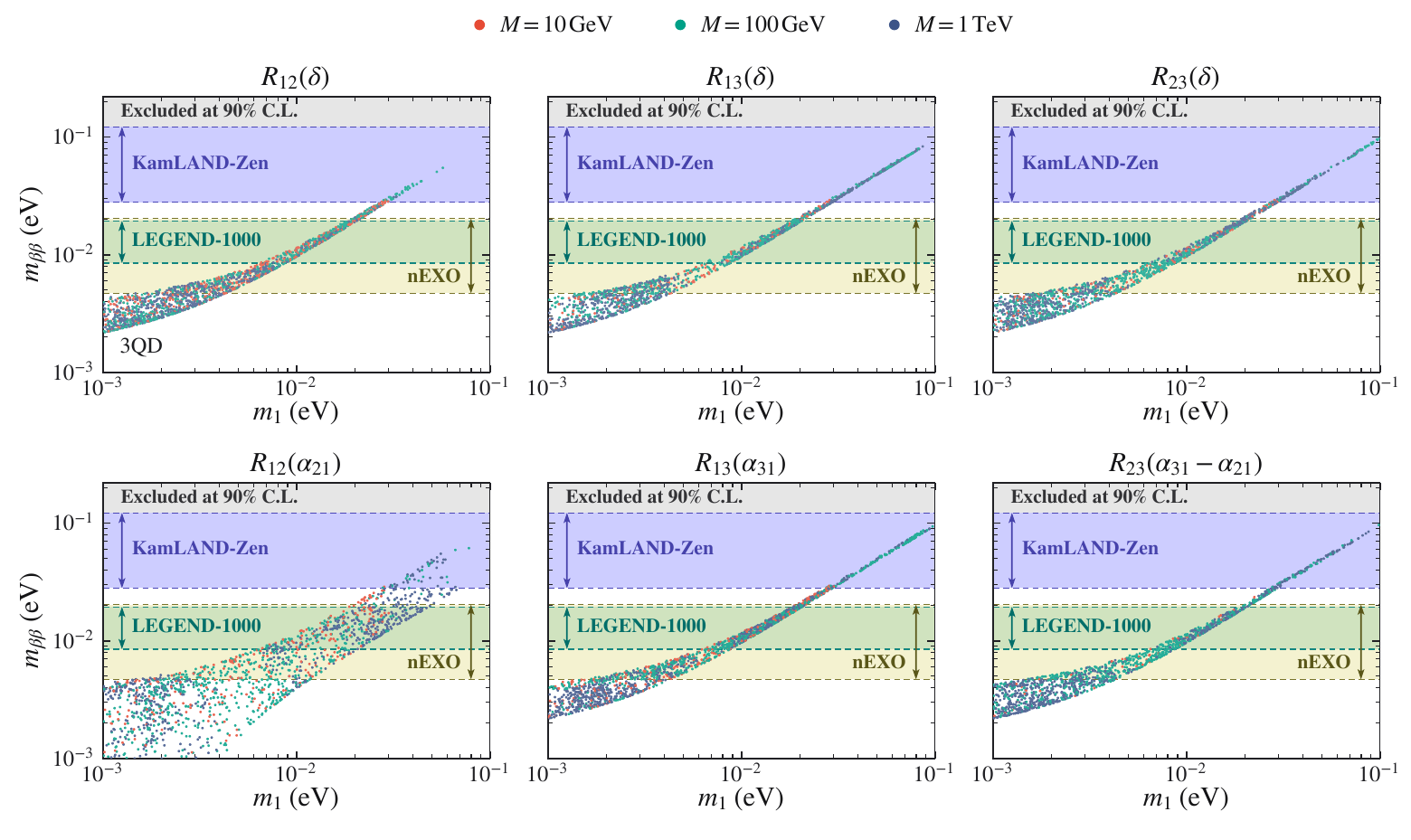}
\caption{\label{fig:fig6}Same as Fig.~\ref{fig:fig5}, but for $3$QD scenario.}
\end{center}
\end{figure*}

For both the 2QD and the 3QD scenarios, we calculate the standard light neutrino contribution to the effective mass $m_{\beta\beta}$. 
Only parameter points that reproduce the observed baryon asymmetry within its $1\sigma$ range are retained. 
Although the third RHN state in the 2QD scenario is omitted from the leptogenesis dynamics, it remains part of the seesaw reconstruction of the light-neutrino mass matrix. 
We therefore study the dependence of $m_{\beta\beta}$ on the lightest neutrino mass $m_1$ in both heavy RHN mass patterns. 

As shown in Figs.~\ref{fig:fig5} and~\ref{fig:fig6}, for a given source of CP violation, the successful leptogenesis points span a broader region of the $(m_1,m_{\beta\beta})$ plane in 2QD scenario than in 3QD scenario. 
This difference is particularly pronounced for the leptogenesis-sourcing RHN pair $N_1N_2$, where the successful leptogenesis points in the 2QD scenario extend to larger values of both the lightest-neutrino mass $m_1$ and the effective mass $m_{\beta\beta}$. 
As can be seen from the figures, $M=10\,\mathrm{GeV}$ accounts for the largest share of viable points in 2QD scenario.
Overall, the possible values of $m_{\beta\beta}$ span a range from the meV scale up to approximately $0.1\mathrm{eV}$ and exhibit an increasing trend with the lightest neutrino mass $m_1$, although its precise value is also affected by interference effects associated with the PMNS phases. 
These predictions can be compared with the sensitivities of current and future experiments. 
KamLAND-Zen places a conservative upper bound of $m_{\beta\beta}<0.122\,\mathrm{eV}$ at $90\%$ confidence~\cite{KamLAND-Zen:2024eml}.
The viable points shown in Figs.~\ref{fig:fig5} and~\ref{fig:fig6} satisfy this bound.
After ten years of data taking, the projected $90\%$ confidence-level~(C.L.) exclusion sensitivities to $m_{\beta\beta}$ range from $8.5$ to $19.4\,\mathrm{meV}$ for LEGEND-1000~\cite{LEGEND:2021bnm} and from $4.7$ to $20.3\,\mathrm{meV}$ for nEXO~\cite{nEXO:2021ujk}, depending on the nuclear matrix elements used.
These experiments could therefore probe part of the parameter space compatible with successful leptogenesis.
This indicates that future neutrinoless double-beta decay searches will provide complementary constraints on the light-neutrino mass spectrum and the PMNS phases.

\subsection{\label{sec:5.2}Active-sterile neutrino mixing }

\begin{figure*}[htpb]
\begin{center}
\includegraphics[width=1\textwidth]{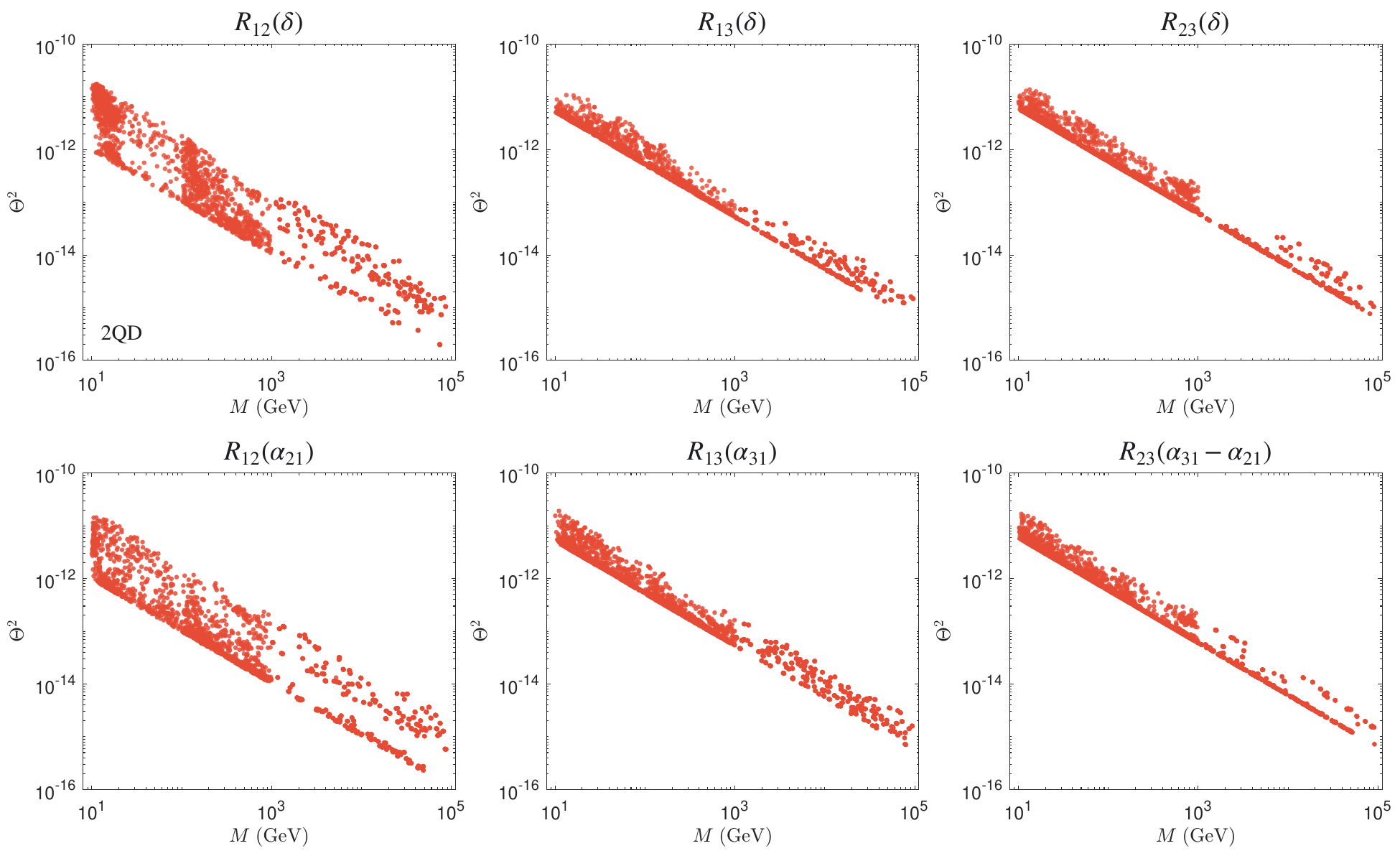}
\caption{\label{fig:fig7}The distribution of the active-sterile neutrino mixing strength $\Theta^2$ in the $(M,\Theta^2)$ plane for the successful leptogenesis points, where $M$ denotes the average mass of the leptogenesis-sourcing RHN pair.
The three columns correspond to the leptogenesis-sourcing RHN pairs $N_1N_2$, $N_1N_3$, and $N_2N_3$, respectively.
The upper and lower panels display the results for the Dirac-only and Majorana-only CP-violating scenarios, respectively.}
\end{center}
\end{figure*}

\begin{figure*}[htpb]
\begin{center}
\includegraphics[width=1\textwidth]{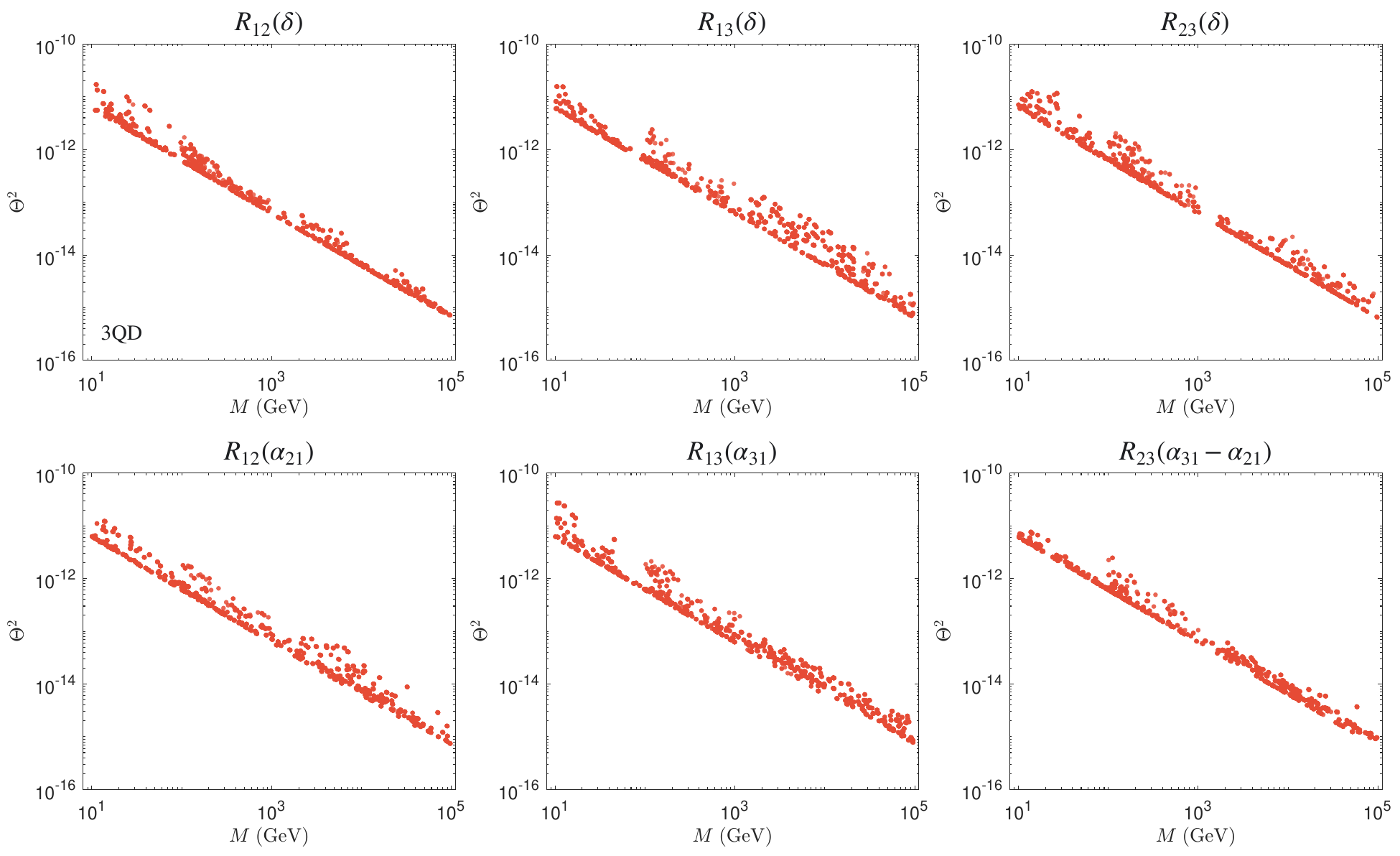}
\caption{\label{fig:fig8}Same as Fig.~\ref{fig:fig7}, but for $3$QD scenario.}
\end{center}
\end{figure*}

To characterize the active-sterile neutrino mixing structure compatible with successful leptogenesis, the distributions of successful parameter points in the $(M,\Theta^2)$ (see Eq.~\eqref{Theta} for the definition of $\Theta^2$) plane are examined for both the 2QD and 3QD scenarios.
In the seesaw approximation, the active-sterile neutrino mixing matrix elements are given by
\begin{equation}
\Theta_{\alpha I}
\simeq
\frac{vY_{\alpha I}}{M_I},
\end{equation}
where $\alpha=e,\mu,\tau$ denotes the active-neutrino flavor and
$I=1,2,3$ labels the RHNs. 
The magnitude of $\Theta_{\alpha I}$ is determined by the Yukawa coupling strength and the RHN mass, and it quantifies the strength of the active-sterile neutrino mixing.

For nearly degenerate RHNs, the individual states cannot be resolved experimentally. We therefore sum their contributions to the active-sterile mixing and define the flavor-resolved mixing strength as
\begin{equation}
\Theta_\alpha^2
\equiv
\sum_{I\in\mathcal{S}}
|\Theta_{\alpha I}|^2 ,
\end{equation}
where the summation set $\mathcal{S}$ depends on the RHN mass spectrum. 
For the $2$QD scenario, the much heavier third RHN is decoupled from the reported mixing strength, leaving only the quasi-degenerate pair,
\begin{equation}
\mathcal{S}=\{I,J\}\subset\{1,2,3\},\qquad I<J .
\end{equation}
For the 3QD scenario, all three RHNs contribute to the mixing strength,
\begin{equation}
\mathcal{S}=\{1,2,3\}.
\end{equation}
The total active-sterile neutrino mixing strength is further defined as
\begin{equation}
\Theta^2
=
\sum_{\alpha=e,\mu,\tau}
\Theta_\alpha^2,
\label{Theta}
\end{equation}
which quantifies the overall mixing strength between the quasi-degenerate RHNs and all three active-neutrino flavors.

Figs.~\ref{fig:fig7} and \ref{fig:fig8} show the distributions of successful leptogenesis points in the $(M,\Theta^2)$ plane for the 2QD and 3QD scenarios, respectively.
In both figures, the columns correspond, from left to right, to the leptogenesis-sourcing RHN pairs $N_1N_2$, $N_1N_3$, and $N_2N_3$.
For each pair, the upper and lower panels display the results for the Dirac-only and Majorana-only CP-violating scenarios, respectively.
The resulting mass-mixing correlations provide a
basis for exploring the direct-search prospects of RHNs compatible with successful leptogenesis.

As can be seen from these figures, in both the 2QD and 3QD scenarios, the active-sterile neutrino mixing strength $\Theta^2$ of the successful leptogenesis points exhibits a decreasing trend with increasing average mass $M$ of the leptogenesis-sourcing RHN pair.
This behaviour is qualitatively consistent with the standard seesaw scaling,
\begin{equation}
\Theta^2\sim\frac{m_\nu}{M},
\end{equation}
which is expected in the present setup since the $R$ matrix is taken to be real and therefore does not introduce the exponential enhancement associated with imaginary rotation angles.
The number of parameter points that yield successful leptogenesis is nearly the same across all panels of Figs.~\ref{fig:fig7} and ~\ref{fig:fig8}. 
These points span a wider region in the 2QD scenario and exhibit more overlap in the 3QD scenario. 
This difference is most pronounced for the leptogenesis-source RHN pair $N_1N_2$ and arises primarily from the negligible role of washout effects from the third RHN in the 2QD scenario.
Furthermore, even for a fixed source of CP violation, the distribution of parameter points that yield successful leptogenesis depends on which RHN pair serves as the leptogenesis source.

Our 3QD Dirac-only scenario can be viewed as a restricted
real $R$ realization of the more general three-RHN framework studied in
Ref.~\cite{Granelli:2026qss}. 
Both analyses demonstrate that successful leptogenesis can be achieved with the PMNS Dirac phase as the only source of CP violation.
The main difference is that Ref.~\cite{Granelli:2026qss} allows a CP-conserving but non-real $R$ matrix with a purely imaginary parameter, which can enhance the Yukawa couplings and active-sterile  neutrino mixing through the complex rotation.
In contrast, the real $R$ structure adopted in this work does not feature such an enhancement and provides a more conservative benchmark.
Consequently, the viable parameter points obtained here follow approximately the standard seesaw scaling $\Theta^2\sim m_\nu/M$ and occupy a lower active-sterile  neutrino mixing region.
This demonstrates that Dirac-phase leptogenesis remains viable even in the absence of high-energy CI enhancement, providing a minimal framework to study the connection between low-energy CP violation and leptogenesis.

To assess the prospects for direct RHN searches, we consider current experimental constraints and projected sensitivities at two representative RHN masses.
At $M=10\,\mathrm{GeV}$, ATLAS excludes the range $6\times10^{-7}\lesssim\Theta^2\lesssim2\times10^{-5}$ at 95\% C.L. for its NO benchmark with two quasi-degenerate RHNs in the Majorana limit~\cite{ATLAS:2025HNL}.
At $M\simeq30\,\mathrm{GeV}$, a study of displaced dilepton decays at FCC-ee projects sensitivity to $\Theta^2$ down to a few times $10^{-11}$, depending on the flavor composition~\cite{Ajmal:2025FCCee}.

For comparison, our numerical results show that, near $M=30\,\mathrm{GeV}$, all viable points in both the 2QD and 3QD scenarios satisfy $\Theta^2<10^{-11}$, placing them below the projected sensitivity of the FCC-ee search.
This indicates that successful leptogenesis driven solely by low-energy CP violation can be realized even for active-sterile neutrino mixing strengths that remain challenging to probe in future direct searches.

\subsection{\label{sec:5.3}Flavor composition}

\begin{figure*}[htpb]
\begin{center}
\includegraphics[width=1\textwidth]{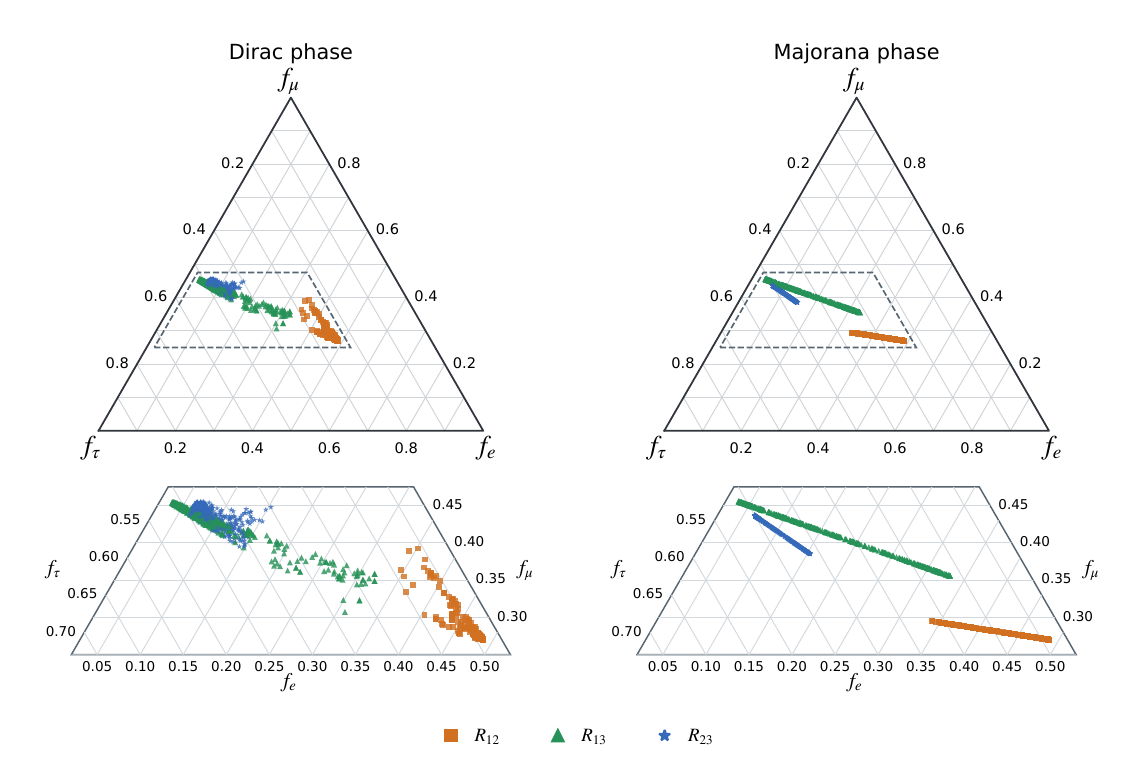}
\caption{\label{fig:fig9}Flavor compositions of the active-sterile neutrino mixing for successful leptogenesis points  in the 2QD scenario.
The left and right panels correspond to CP violation originating from the Dirac phase and the Majorana-phase combination, respectively.
The successful leptogenesis points obtained for the leptogenesis-sourcing RHN pairs $N_1N_2$, $N_1N_3$, and $N_2N_3$ are denoted by orange squares, green triangles,
and blue stars, respectively.}
\end{center}
\end{figure*}
\begin{figure*}[htpb]
\begin{center}
\includegraphics[width=1\textwidth]{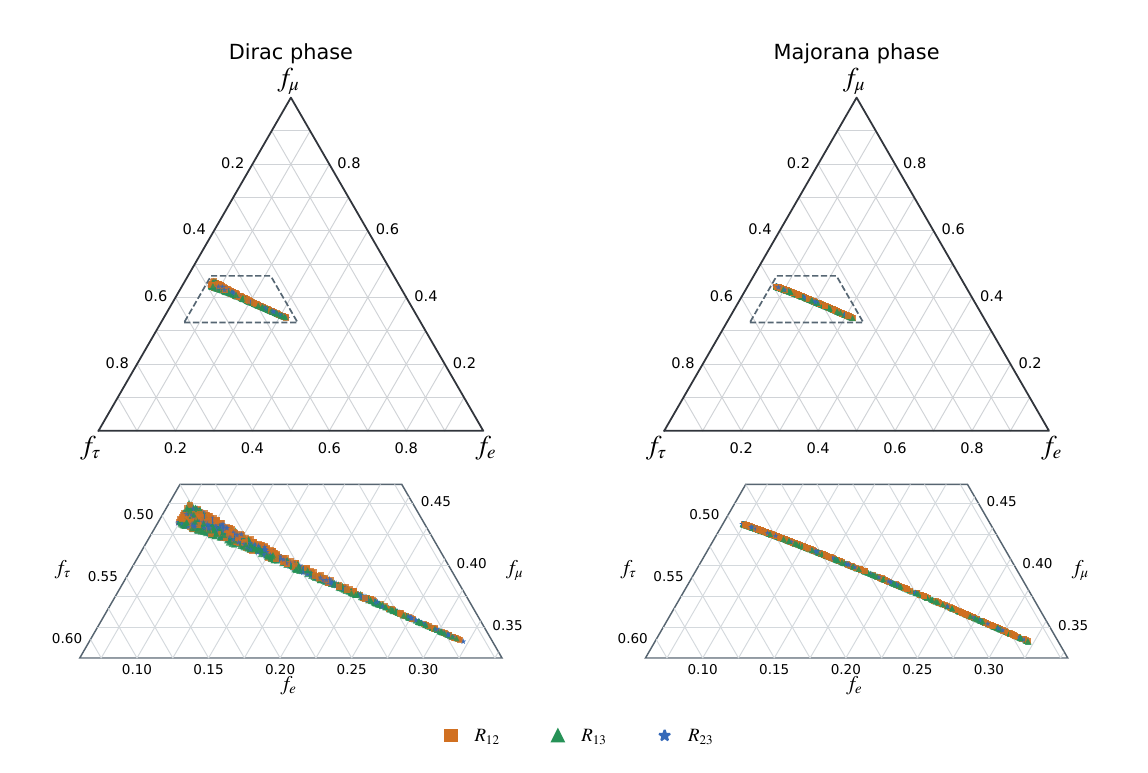}
\caption{\label{fig:fig10}Same as Fig.~\ref{fig:fig9}, but for $3$QD scenario.
}
\end{center}
\end{figure*}

Beyond the total active-sterile neutrino mixing strength $\Theta^2$, its flavor composition is also relevant to experimental searches for RHNs. 
The relative mixing strengths in the $e$, $\mu$, and $\tau$ flavors can help identify which flavor channel may offer better prospects for probing the parameter space compatible with successful leptogenesis. We therefore examine the normalized flavor composition of the viable parameter points and compare its dependence on the leptogenesis-sourcing RHN pairs and the source of CP violation for the
different RHN mass spectra.
For this purpose, we define the normalized flavor mixing fractions as
\begin{equation}
    f_\alpha \equiv \frac{\Theta_\alpha^2}{\Theta^2},
    \qquad
    f_e + f_\mu + f_\tau = 1.
    \label{eq:flavor_mixing_fractions}
\end{equation}
To study the flavor composition, we perform an initial scan over the full mass range specified in Section~\ref{sec:4} ($0.1\,\mathrm{GeV}\leq M\leq 10^5\,\mathrm{GeV}$).
The corresponding flavor triangles for the successful leptogenesis points are shown in Figs.~\ref{fig:fig9} and~\ref{fig:fig10}.
They illustrate the flavor composition of the active-sterile neutrino mixing strength.

In the 2QD scenario, Fig.~\ref{fig:fig9} shows that the points corresponding to the leptogenesis-sourcing RHN pair $N_1N_2$ lie in an electron-rich region of the flavor triangle, whereas those corresponding to the $N_1N_3$ and $N_2N_3$ pairs extend toward the $\mu$--$\tau$ edge.
For a single real rotation $R_{IJ}(\omega)$, the interference terms cancel in the sum $|\Theta_{\alpha i}|^2+|\Theta_{\alpha j}|^2$ to leading order of the relative mass splitting of the RHN pair.
Therefore, the normalized flavor fractions are 
\begin{equation}
 f_\alpha^{\mathrm{2QD}} 
 \simeq
 \frac{m_i|U_{\alpha i}|^2+m_j|U_{\alpha j}|^2}{m_i+m_j},
\end{equation}
where the fractions are independent of both the rotation angle $\omega$ and the Majorana phases.

When CP violation originates exclusively from the Majorana phase of
the $U_{\mathrm{PMNS}}$ matrix, we set the Dirac phase $\delta=0$ and fix the mixing angles at their measured values, so varying $m_1$ traces a line segment for each RHN pair in the right panel of Fig.~\ref{fig:fig9}.
The successful leptogenesis points span $f_e\simeq0.34\text{--}0.49$, with $f_\mu$ confined to approximately $0.27\text{--}0.30$ in the $R_{12}$ case; they cover a wider  electron-fraction range, $f_e\simeq0.04\text{--}0.33$ in the $R_{13}$ case, whereas the points of the $R_{23}$ case are concentrated at $f_e\simeq0.06\text{--}0.15$.
At a given $f_e$ within their common range, $f_\mu$ is smaller for
the $R_{23}$ case than the $R_{13}$ case.

As shown in the left panel, varying the Dirac phase $\delta$ changes $f_\mu$ and $f_\tau$ through terms proportional to $\cos\delta$, while $f_e$ remains unchanged at leading order for fixed $m_1$.
For the $R_{12}$ case, the coefficient of $\cos\delta$ in $f_\mu$ is proportional to $(m_1-m_2)/(m_1+m_2)$.
Thus, the band is widest at small $m_1$, where the sampled values of $f_\mu$ reach approximately $0.39$.
The corresponding coefficient for the $R_{13}$ case is proportional
to $m_1/(m_1+m_3)$, leading to a wider band at larger $m_1$.
The bands overlap appreciably at small electron fractions of this panel in the $R_{13}$ and $R_{23}$ cases.

In the $3$QD scenario, all three RHNs contribute to the mixing strength.
To leading order of their relative mass splittings, the orthogonality relation $R^T R=\mathbb{I}_3$ gives
\begin{equation}
 f_\alpha^{\mathrm{3QD}}
 \simeq
 \frac{m_1|U_{\alpha1}|^2+m_2|U_{\alpha2}|^2+m_3|U_{\alpha3}|^2}
      {m_1+m_2+m_3}.
\end{equation}
This equation is independent of the choice of the rotation $R_{IJ}$, which accounts for the overlap of the three samples in Fig.~\ref{fig:fig10}.
Near $m_1=10^{-3}\,\mathrm{eV}$, the electron fraction is approximately $0.074$, while varying the Dirac phase gives $f_\mu\simeq0.43\text{--}0.45$ and a compensating change in $f_\tau$.
Near $m_1=0.1\,\mathrm{eV}$, the band narrows around $(f_e,f_\mu,f_\tau)\simeq(0.32,0.34,0.34)$ as the light-neutrino masses approach degeneracy.
In the Majorana-phase panel, fixing $\delta=0$ restricts all three samples to the same one-parameter curve at leading order.
Within the parameter space studied here, a measured electron fraction near $0.45$ would favor the $2$QD $N_1N_2$ configuration, whereas flavor compositions in the overlapping regions would require additional observables to distinguish the underlying RHN spectrum.

\section{\label{sec:6}Summary}

In summary, we have investigated whether the CP-violating phases of the PMNS matrix alone can account for the observed baryon asymmetry through low-scale leptogenesis in a type-I seesaw model with three RHNs, in which while all three RHNs contribute to the light-neutrino mass matrix, only a single quasi-degenerate pair of them generates the lepton asymmetry.
The setup in this paper permits three nonzero light-neutrino masses while keeping the lepton asymmetry generation dynamics tractable.
Such a restricted Yukawa structure is theoretically well-motivated, as it can arise naturally in flavor models with suitable residual CP symmetries.
In the CI parametrization of the neutrino Yukawa couplings, we retain only the real rotation angle of the $R$ matrix associated with the RHN pair configuration that sources leptogenesis and set the other two angles to zero.
Having a possible origin from residual CP symmetries, this setup ties the source of the lepton asymmetry to low-energy neutrino parameters.
The small mass splitting of the RHN pair allows leptogenesis to occur at experimentally accessible mass scales.

We considered two RHN mass spectra.
In the 2QD spectrum, the third RHN is much heavier than the leptogenesis-sourcing RHN pair, and its impacts on leptogenesis can be safely neglected.
In the 3QD spectrum, all three RHNs have similar masses, allowing the third state to partially wash out the lepton asymmetry generated by the other two RHNs.
In both spectra, the third RHN enters the seesaw reconstruction and thus affects the Yukawa and light-neutrino mass matrix structures.

Using \texttt{ULYSSES}, we solved the flavor-dependent kinetic equations for each RHN pair configuration, scanning separately over the PMNS Dirac phase and the relevant Majorana phase or combination.
For both mass spectra, either CP-violating source can reproduce the observed baryon asymmetry within its $1\sigma$ range.
The viable regions depend on the leptogenesis-sourcing RHN pair and the CP-violating source.
The additional washout effects from the third RHN in the 3QD scenario lead to a more constrained distribution of the successful leptogenesis points, with fewer successful points at larger $m_1$ values for certain RHN pairings.

For the viable points, we evaluated the light neutrino contribution to the effective mass $m_{\beta\beta}$ in neutrinoless double-beta decay, as well as the strength and flavor composition of active-sterile neutrino mixing.
The predicted $m_{\beta\beta}$ generally increases with the lightest neutrino mass, with a spread arising from interference among the PMNS phases.
Some viable points lie within the projected sensitivity of future neutrinoless double-beta decay experiments.
The total mixing strength approximately follows the standard seesaw scaling $\Theta^2\sim m_\nu/M$.
In the 2QD scenario, the flavor fractions depend on the leptogenesis-sourcing RHN pair.
The samples of the $R_{13}$ and $R_{23}$ case overlap in the Dirac-phase scan but trace distinct line segments in the Majorana-phase
scan.
In the 3QD scenario, the flavor fractions are independent of the choice of RHN pair at leading order in their relative mass splittings.

These results establish a benchmark intermediate between the minimal two-RHN framework and the fully general three-RHN seesaw.
This benchmark retains the contribution of all three RHNs to light-neutrino masses while demonstrating that a single real CI rotation angle suffices for leptogenesis driven solely by the PMNS phases.
Future measurements of the Dirac phase, searches for neutrinoless double-beta decay, and flavor-sensitive searches for heavy neutral leptons can probe complementary predictions of this benchmark.

\renewcommand{\acknowledgmentsname}{\texorpdfstring{\NoCaseChange{Acknowledgements}}{Acknowledgements}}
\begin{acknowledgments}
This work was supported in part by the National Natural Science Foundation of China under Grant No.~12475112 and 12447101, Liaoning Revitalization Talents Program under Grant No.~XLYC2403152.
\end{acknowledgments}

\clearpage

\bibliography{references}

@article{Minkowski1977,
  author        = {Minkowski, P.},
  title         = {{$\mu\to e\gamma$ at a rate of one out of $10^{9}$ muon decays}},
  journal       = {Phys. Lett. B},
  volume        = {67},
  pages         = {421--428},
  year          = {1977},
  doi           = {10.1016/0370-2693(77)90435-X}
}

@article{MohapatraSenjanovic1980,
  author        = {Mohapatra, R. N. and Senjanovic, G.},
  title         = {{Neutrino mass and spontaneous parity nonconservation}},
  journal       = {Phys. Rev. Lett.},
  volume        = {44},
  pages         = {912},
  year          = {1980},
  doi           = {10.1103/PhysRevLett.44.912}
}

@article{CasasIbarra2001,
  author        = {Casas, J. A. and Ibarra, A.},
  title         = {{Oscillating neutrinos and $\mu\to e\gamma$}},
  journal       = {Nucl. Phys. B},
  volume        = {618},
  pages         = {171--204},
  year          = {2001},
  doi           = {10.1016/S0550-3213(01)00475-8},
  eprint        = {hep-ph/0103065},
  archivePrefix = {arXiv}
}

@article{ARS1998,
  author        = {Akhmedov, E. Kh. and Rubakov, V. A. and Smirnov, A. Yu.},
  title         = {{Baryogenesis via neutrino oscillations}},
  journal       = {Phys. Rev. Lett.},
  volume        = {81},
  pages         = {1359--1362},
  year          = {1998},
  doi           = {10.1103/PhysRevLett.81.1359},
  eprint        = {hep-ph/9803255},
  archivePrefix = {arXiv}
}

@article{PilaftsisUnderwood2004,
  author        = {Pilaftsis, A. and Underwood, T. E. J.},
  title         = {{Resonant leptogenesis}},
  journal       = {Nucl. Phys. B},
  volume        = {692},
  pages         = {303--345},
  year          = {2004},
  doi           = {10.1016/j.nuclphysb.2004.05.029},
  eprint        = {hep-ph/0309342},
  archivePrefix = {arXiv}
}

@article{ULYSSESv2,
  author        = {Granelli, A. and
                   Leslie, C. and
                   Perez-Gonzalez, Y. F. and
                   Schulz, H. and
                   Shuve, B. and
                   Turner, J. and
                   Walker, R.},
  title         = {{ULYSSES, Universal LeptogeneSiS Equation Solver: version 2}},
  journal       = {Comput. Phys. Commun.},
  volume        = {291},
  pages         = {108834},
  year          = {2023},
  doi           = {10.1016/j.cpc.2023.108834},
  eprint        = {2301.05722},
  archivePrefix = {arXiv},
  primaryClass  = {hep-ph}
}

@misc{ULYSSESv3,
  author        = {Granelli, A. and
                   Klari{\'c}, J. and
                   Pasari, D. and
                   Perez-Gonzalez, Y. F. and
                   Turner, J.},
  title         = {{ULYSSES the Third: An odyssey towards a unified Python toolkit for leptogenesis}},
  year          = {2026},
  eprint        = {2605.16540},
  archivePrefix = {arXiv},
  primaryClass  = {hep-ph}
}

@misc{Granelli:2026qss,
  author        = {Granelli, A. and Klari{\'c}, J. and Petcov, S. T.},
  title         = {{Dirac-phase CP-violation in the low-scale type-I seesaw with three right-handed neutrinos}},
  year          = {2026},
  eprint        = {2605.31454},
  archivePrefix = {arXiv},
  primaryClass  = {hep-ph}
}

@article{Hernandez:2016kel,
  author        = {Hern{\'a}ndez, P. and
                   Kekic, M. and
                   L{\'o}pez-Pav{\'o}n, J. and
                   Racker, J. and
                   Salvado, J.},
  title         = {{Testable baryogenesis in seesaw models}},
  journal       = {JHEP},
  volume        = {2016},
  number        = {08},
  pages         = {157},
  year          = {2016},
  doi           = {10.1007/JHEP08(2016)157},
  eprint        = {1606.06719},
  archivePrefix = {arXiv},
  primaryClass  = {hep-ph}
}

@article{ChenDingKing2016,
  author        = {Chen, P. and Ding, G.-J. and King, S. F.},
  title         = {{Leptogenesis and residual CP symmetry}},
  journal       = {JHEP},
  volume        = {2016},
  number        = {03},
  pages         = {206},
  year          = {2016},
  doi           = {10.1007/JHEP03(2016)206},
  eprint        = {1602.03873},
  archivePrefix = {arXiv},
  primaryClass  = {hep-ph}
}

@article{Sphaleron2014,
  author        = {D'Onofrio, M. and Rummukainen, K. and Tranberg, A.},
  title         = {{Sphaleron rate in the minimal Standard Model}},
  journal       = {Phys. Rev. Lett.},
  volume        = {113},
  pages         = {141602},
  year          = {2014},
  doi           = {10.1103/PhysRevLett.113.141602},
  eprint        = {1404.3565},
  archivePrefix = {arXiv},
  primaryClass  = {hep-ph}
}

@article{Yanagida:1980xy,
  author        = {Yanagida, T.},
  title         = {{Horizontal symmetry and masses of neutrinos}},
  journal       = {Prog. Theor. Phys.},
  volume        = {64},
  pages         = {1103},
  year          = {1980},
  doi           = {10.1143/PTP.64.1103},
  reportNumber  = {TU-80-208}
}

@misc{gellmann2013complexspinorsunifiedtheories,
  author        = {Gell-Mann, M. and Ramond, P. and Slansky, R.},
  title         = {{Complex spinors and unified theories}},
  year          = {2013},
  eprint        = {1306.4669},
  archivePrefix = {arXiv},
  primaryClass  = {hep-th}
}

@article{Glashow:1979nm,
  author        = {Glashow, S. L.},
  editor        = {L{\'e}vy, M. and
                   Basdevant, J.-L. and
                   Speiser, D. and
                   Weyers, J. and
                   Gastmans, R. and
                   Jacob, M.},
  title         = {{The future of elementary particle physics}},
  journal       = {NATO Sci. Ser. B},
  volume        = {61},
  pages         = {687},
  year          = {1980},
  doi           = {10.1007/978-1-4684-7197-7_15},
  reportNumber  = {HUTP-79-A059}
}

@article{Abada:2018oly,
  author        = {Abada, A. and
                   Arcadi, G. and
                   Domcke, V. and
                   Drewes, M. and
                   Klari{\'c}, J. and
                   Lucente, M.},
  title         = {{Low-scale leptogenesis with three heavy neutrinos}},
  journal       = {JHEP},
  volume        = {2019},
  number        = {01},
  pages         = {164},
  year          = {2019},
  doi           = {10.1007/JHEP01(2019)164},
  eprint        = {1810.12463},
  archivePrefix = {arXiv},
  primaryClass  = {hep-ph},
  reportNumber  = {CP3-18-59, DESY 18-174, DESY-18-174, LPT-Orsay-18-85}
}

@article{Moffat:2018smo,
  author        = {Moffat, K. and Pascoli, S. and Petcov, S. T. and Turner, J.},
  title         = {{Leptogenesis from low energy CP violation}},
  journal       = {JHEP},
  volume        = {2019},
  number        = {03},
  pages         = {034},
  year          = {2019},
  doi           = {10.1007/JHEP03(2019)034},
  eprint        = {1809.08251},
  archivePrefix = {arXiv},
  primaryClass  = {hep-ph},
  reportNumber  = {IPPP/18/79, SISSA 38/2018/FISI, IPMU18-0151, FERMILAB-PUB-18-382-T}
}

@article{Zhao:2021efc,
  author        = {Zhao, Z.-h. and Zhao, X.-Y. and Bao, H.-C.},
  title         = {{Simplified textures of the seesaw model for trimaximal neutrino mixing}},
  journal       = {Phys. Rev. D},
  volume        = {105},
  number        = {3},
  pages         = {035011},
  year          = {2022},
  doi           = {10.1103/PhysRevD.105.035011},
  eprint        = {2104.05394},
  archivePrefix = {arXiv},
  primaryClass  = {hep-ph}
}

@article{Xing:2020ghj,
  author        = {Xing, Z.-z. and Zhang, D.},
  title         = {{Bridging resonant leptogenesis and low-energy CP violation with an RGE-modified seesaw relation}},
  journal       = {Phys. Lett. B},
  volume        = {804},
  pages         = {135397},
  year          = {2020},
  doi           = {10.1016/j.physletb.2020.135397},
  eprint        = {2003.06312},
  archivePrefix = {arXiv},
  primaryClass  = {hep-ph}
}

@article{Granelli:2023tcj,
  author        = {Granelli, A. and Pascoli, S. and Petcov, S. T.},
  title         = {{Low-scale leptogenesis with low-energy Dirac CP-violation}},
  journal       = {Phys. Rev. D},
  volume        = {108},
  number        = {10},
  pages         = {L101302},
  year          = {2023},
  doi           = {10.1103/PhysRevD.108.L101302},
  eprint        = {2307.07476},
  archivePrefix = {arXiv},
  primaryClass  = {hep-ph}
}

@article{Asaka:2018hyk,
  author        = {Asaka, T. and Yoshida, T.},
  title         = {{Resonant leptogenesis at TeV-scale and neutrinoless double beta decay}},
  journal       = {JHEP},
  volume        = {2019},
  number        = {09},
  pages         = {089},
  year          = {2019},
  doi           = {10.1007/JHEP09(2019)089},
  eprint        = {1812.11323},
  archivePrefix = {arXiv},
  primaryClass  = {hep-ph}
}

@article{Pascoli:2006ie,
  author        = {Pascoli, S. and Petcov, S. T. and Riotto, A.},
  title         = {{Connecting low energy leptonic CP-violation to leptogenesis}},
  journal       = {Phys. Rev. D},
  volume        = {75},
  pages         = {083511},
  year          = {2007},
  doi           = {10.1103/PhysRevD.75.083511},
  eprint        = {hep-ph/0609125},
  archivePrefix = {arXiv},
  reportNumber  = {CERN-PH-TH-2006-179, IPPP-06-63, DCPT-06-126}
}

@article{Pascoli:2006ci,
  author        = {Pascoli, S. and Petcov, S. T. and Riotto, A.},
  title         = {{Leptogenesis and low energy CP violation in neutrino physics}},
  journal       = {Nucl. Phys. B},
  volume        = {774},
  pages         = {1--52},
  year          = {2007},
  doi           = {10.1016/j.nuclphysb.2007.02.019},
  eprint        = {hep-ph/0611338},
  archivePrefix = {arXiv},
  reportNumber  = {DCPT-06-166, CERN-PH-TH-2006-213, IPPP-06-83, SISSA-71-2006-EP}
}

@article{Pas:2015eia,
  author        = {P{\"a}s, H. and Rodejohann, W.},
  title         = {{Neutrinoless double beta decay}},
  journal       = {New J. Phys.},
  volume        = {17},
  number        = {11},
  pages         = {115010},
  year          = {2015},
  doi           = {10.1088/1367-2630/17/11/115010},
  eprint        = {1507.00170},
  archivePrefix = {arXiv},
  primaryClass  = {hep-ph}
}

@article{Fukugita:1986hr,
  author        = {Fukugita, M. and Yanagida, T.},
  title         = {{Baryogenesis without grand unification}},
  journal       = {Phys. Lett. B},
  volume        = {174},
  pages         = {45--47},
  year          = {1986},
  doi           = {10.1016/0370-2693(86)91126-3},
  reportNumber  = {RIFP-641}
}

@article{Buchmuller:2005eh,
  author        = {Buchmuller, W. and Peccei, R. D. and Yanagida, T.},
  title         = {{Leptogenesis as the origin of matter}},
  journal       = {Annu. Rev. Nucl. Part. Sci.},
  volume        = {55},
  pages         = {311--355},
  year          = {2005},
  doi           = {10.1146/annurev.nucl.55.090704.151558},
  eprint        = {hep-ph/0502169},
  archivePrefix = {arXiv},
  reportNumber  = {DESY-05-031}
}

@article{Davidson:2008bu,
  author        = {Davidson, S. and Nardi, E. and Nir, Y.},
  title         = {{Leptogenesis}},
  journal       = {Phys. Rep.},
  volume        = {466},
  pages         = {105--177},
  year          = {2008},
  doi           = {10.1016/j.physrep.2008.06.002},
  eprint        = {0802.2962},
  archivePrefix = {arXiv},
  primaryClass  = {hep-ph}
}

@article{King_2007,
  author        = {King, S. F.},
  title         = {{Invariant see-saw models and sequential dominance}},
  journal       = {Nucl. Phys. B},
  volume        = {786},
  number        = {1--2},
  pages         = {52--83},
  year          = {2007},
  month         = dec,
  doi           = {10.1016/j.nuclphysb.2007.06.024},
  url           = {http://dx.doi.org/10.1016/j.nuclphysb.2007.06.024},
  issn          = {0550-3213},
  publisher     = {Elsevier BV}
}

@article{Hagedorn_2017,
  author        = {Hagedorn, C. and Molinaro, E.},
  title         = {{Flavor and CP symmetries for leptogenesis and $0\nu\beta\beta$ decay}},
  journal       = {Nucl. Phys. B},
  volume        = {919},
  pages         = {404--469},
  year          = {2017},
  month         = jun,
  doi           = {10.1016/j.nuclphysb.2017.03.015},
  url           = {http://dx.doi.org/10.1016/j.nuclphysb.2017.03.015},
  issn          = {0550-3213},
  publisher     = {Elsevier BV}
}

@article{Zhao:2024uid,
  author        = {Zhao, Z.-h. and Zhang, J. and Wu, X.-Y.},
  title         = {{Purely flavored leptogenesis from a sudden mass gain of right-handed neutrinos}},
  journal       = {JHEP},
  volume        = {2024},
  number        = {09},
  pages         = {094},
  year          = {2024},
  doi           = {10.1007/JHEP09(2024)094},
  eprint        = {2403.18630},
  archivePrefix = {arXiv},
  primaryClass  = {hep-ph}
}

@article{Davidson:2002qv,
  author        = {Davidson, S. and Ibarra, A.},
  title         = {{A lower bound on the right-handed neutrino mass from leptogenesis}},
  journal       = {Phys. Lett. B},
  volume        = {535},
  pages         = {25--32},
  year          = {2002},
  doi           = {10.1016/S0370-2693(02)01735-5},
  eprint        = {hep-ph/0202239},
  archivePrefix = {arXiv},
  reportNumber  = {OUTP-02-10P, IPPP-02-16, DCPT-02-32}
}

@article{Buchmuller:2004nz,
  author        = {Buchmuller, W. and Di Bari, P. and Plumacher, M.},
  title         = {{Leptogenesis for pedestrians}},
  journal       = {Ann. Phys.},
  volume        = {315},
  pages         = {305--351},
  year          = {2005},
  doi           = {10.1016/j.aop.2004.02.003},
  eprint        = {hep-ph/0401240},
  archivePrefix = {arXiv},
  reportNumber  = {DESY-03-100, UAB-FT-551, CERN-TH-2003-199}
}

@article{Branco:2006ce,
  author        = {Branco, G. C. and Gonzalez Felipe, R. and Joaquim, F. R.},
  title         = {{A new bridge between leptonic CP violation and leptogenesis}},
  journal       = {Phys. Lett. B},
  volume        = {645},
  pages         = {432--436},
  year          = {2007},
  doi           = {10.1016/j.physletb.2006.12.060},
  eprint        = {hep-ph/0609297},
  archivePrefix = {arXiv},
  reportNumber  = {DFPD-06-TH-11}
}

@article{Uhlig:2006xf,
  author        = {Uhlig, S.},
  title         = {{Minimal lepton flavour violation and leptogenesis with exclusively low-energy CP violation}},
  journal       = {JHEP},
  volume        = {2007},
  number        = {11},
  pages         = {066},
  year          = {2007},
  doi           = {10.1088/1126-6708/2007/11/066},
  eprint        = {hep-ph/0612262},
  archivePrefix = {arXiv},
  reportNumber  = {TUM-HEP-655-06}
}

@article{Anisimov:2007mw,
  author        = {Anisimov, A. and Blanchet, S. and Di Bari, P.},
  title         = {{Viability of Dirac phase leptogenesis}},
  journal       = {JCAP},
  volume        = {2008},
  number        = {04},
  pages         = {033},
  year          = {2008},
  doi           = {10.1088/1475-7516/2008/04/033},
  eprint        = {0707.3024},
  archivePrefix = {arXiv},
  primaryClass  = {hep-ph}
}

@article{Granelli:2020pim,
  author        = {Granelli, A. and
                   Moffat, K. and
                   Perez-Gonzalez, Y. F. and
                   Schulz, H. and
                   Turner, J.},
  title         = {{ULYSSES: Universal LeptogeneSiS Equation Solver}},
  journal       = {Comput. Phys. Commun.},
  volume        = {262},
  pages         = {107813},
  year          = {2021},
  doi           = {10.1016/j.cpc.2020.107813},
  eprint        = {2007.09150},
  archivePrefix = {arXiv},
  primaryClass  = {hep-ph},
  reportNumber  = {FERMILAB-PUB-20-275-T, SISSA 17/2020/FISI, IPPP/20/30}
}

@article{Esteban:2024eli,
  author        = {Esteban, I. and
                   Gonzalez-Garcia, M. C. and
                   Maltoni, M. and
                   Martinez-Soler, I. and
                   Pinheiro, J. P. and
                   Schwetz, T.},
  title         = {{NuFit-6.0: updated global analysis of three-flavor neutrino oscillations}},
  journal       = {JHEP},
  volume        = {2024},
  number        = {12},
  pages         = {216},
  year          = {2024},
  doi           = {10.1007/JHEP12(2024)216},
  eprint        = {2410.05380},
  archivePrefix = {arXiv},
  primaryClass  = {hep-ph},
  reportNumber  = {IFT-UAM/CSIC-24-140, YITP-SB-2024-24, IPPP/24/64, IPPP/24/64, IFT-UAM/CSIC-24-140, YITP-SB-2024-24}
}

@misc{junocollaboration2026,
  author        = {{JUNO Collaboration}},
  title         = {{Measurement of neutrino oscillation parameters at JUNO and indication of the neutrino mass ordering}},
  year          = {2026},
  eprint        = {2609.37895},
  archivePrefix = {arXiv},
  primaryClass  = {hep-ex}
}

@article{Zhao:2024RGE,
  author        = {Zhao, Z.-h. and Wu, X.-Y. and Zhang, J.},
  title         = {{Complete study of RG evolution induced leptogenesis in flavor symmetry scenarios}},
  journal       = {Phys. Rev. D},
  volume        = {110},
  number        = {7},
  pages         = {075034},
  year          = {2024},
  doi           = {10.1103/PhysRevD.110.075034},
  eprint        = {2407.18285},
  archivePrefix = {arXiv},
  primaryClass  = {hep-ph}
}

@article{KamLAND-Zen:2024eml,
  author        = {Abe, S. and others},
  collaboration = {KamLAND-Zen},
  title         = {{Search for Majorana neutrinos with the complete KamLAND-Zen dataset}},
  journal       = {Phys. Rev. Lett.},
  volume        = {135},
  number        = {26},
  pages         = {262501},
  year          = {2025},
  doi           = {10.1103/jkf6-48j8},
  eprint        = {2406.11438},
  archivePrefix = {arXiv},
  primaryClass  = {hep-ex}
}

@misc{LEGEND:2021bnm,
  author        = {Abgrall, N. and others},
  collaboration = {LEGEND},
  title         = {{The Large Enriched Germanium Experiment for Neutrinoless $\beta\beta$ Decay: LEGEND-1000 preconceptual design report}},
  year          = {2021},
  month         = jul,
  eprint        = {2107.11462},
  archivePrefix = {arXiv},
  primaryClass  = {physics.ins-det}
}

@article{nEXO:2021ujk,
  author        = {Adhikari, G. and others},
  collaboration = {nEXO},
  title         = {{nEXO: neutrinoless double beta decay search beyond $10^{28}$ year half-life sensitivity}},
  journal       = {J. Phys. G},
  volume        = {49},
  number        = {1},
  pages         = {015104},
  year          = {2022},
  doi           = {10.1088/1361-6471/ac3631},
  eprint        = {2106.16243},
  archivePrefix = {arXiv},
  primaryClass  = {nucl-ex}
}

@article{ATLAS:2025HNL,
  author        = {Aad, G. and others},
  collaboration = {ATLAS},
  title         = {{Search for heavy neutral leptons in decays of $W$ bosons using leptonic and semi-leptonic displaced vertices in $\sqrt{s}=13\,\mathrm{TeV}$ $pp$ collisions with the ATLAS detector}},
  journal       = {JHEP},
  volume        = {2025},
  number        = {07},
  pages         = {196},
  year          = {2025},
  doi           = {10.1007/JHEP07(2025)196},
  eprint        = {2503.16213},
  archivePrefix = {arXiv},
  primaryClass  = {hep-ex}
}

@article{Ajmal:2025FCCee,
  author        = {Ajmal, S. and
                   Azzi, P. and
                   Giappichini, S. and
                   Klute, M. and
                   Panella, O. and
                   Presilla, M. and
                   Zuo, X.},
  title         = {{Searching for type I seesaw mechanism in a two heavy neutral leptons scenario at FCC-ee}},
  journal       = {JHEP},
  volume        = {2025},
  number        = {05},
  pages         = {054},
  year          = {2025},
  doi           = {10.1007/JHEP05(2025)054},
  eprint        = {2410.03615},
  archivePrefix = {arXiv},
  primaryClass  = {hep-ph}
}
\end{document}